\documentclass[aps,prl,reprint,10pt,longbibliography,superscriptaddress]{revtex4-2}

\newif\ifwithSM
\withSMtrue
\usepackage{amsmath,amssymb,mathtools,bm}
\usepackage{graphicx}
\usepackage{xcolor}
\usepackage{microtype}
\usepackage{tikz}
\usepackage{pgfplots}
\usepackage{xr-hyper}% cross-references between main and SM (must precede hyperref)
\usepackage[colorlinks=true,citecolor=blue!55!black,urlcolor=blue!55!black,linkcolor=blue!55!black]{hyperref}
\usepackage{orcidlink}

\pgfplotsset{compat=1.18}
\usepgfplotslibrary{groupplots}
\usetikzlibrary{patterns.meta}% hatching of the gap regions in Figs. 3 and 5

\newcommand{\EGChTitle}{Hall Effects by Parametric Driving}

\newcommand{\dd}{\mathrm{d}}
\newcommand{\ii}{\mathrm{i}}
\newcommand{\eps}{\varepsilon}
\newcommand{\bp}{\bm{p}}
\newcommand{\bk}{\bm{k}}
\newcommand{\blambda}{\bm{\lambda}}

\newcommand{\bS}{\bm{S}}

\newcommand{\bu}{\bm{u}}
\newcommand{\bd}{\bm{d}}

\newcommand{\cC}{\mathcal{C}}

\newcommand{\pnint}{\int_{\bp,n}}
\newcommand{\phononpaperdata}{fig}
\newcommand{\spinpaperdata}{fig}
\DeclareMathOperator{\RePart}{Re}
\DeclareMathOperator{\ImPart}{Im}
\ifwithSM\else
\fi

\newcommand{\citeSM}{\ifwithSM\cite{SMarXiv}\else\cite{SM}\fi}

\begin{document}

\title{\EGChTitle}

%% Author list: \input by both EGCh_YY_main.tex and EGCh_YY_supp.tex
\author{Hiroki Yoshida\,\orcidlink{0000-0002-4505-047X}}
\affiliation{Department of Physics, Institute of Science Tokyo,
2-12-1 Ookayama, Meguro-ku, Tokyo 152-8551, Japan}
\affiliation{Department of Applied Physics, The University of Tokyo, 7-3-1 Hongo, Bunkyo-ku, Tokyo 113-8656, Japan}
\affiliation{Center for Emergent Matter Science, RIKEN, 2-1 Hirosawa, Wako, Saitama 351-0198, Japan}
\author{Takehito Yokoyama\,\orcidlink{0000-0003-3496-0125}}
\affiliation{Department of Physics, Institute of Science Tokyo,
2-12-1 Ookayama, Meguro-ku, Tokyo 152-8551, Japan}

\date{\today}

\begin{abstract}
    We theoretically predict Hall effects induced by a slow parametric drive of the system Hamiltonian. Using the semiclassical wave-packet theory and the Boltzmann transport theory in the relaxation-time approximation, we find three drive-induced contributions to the Hall conductivity in addition to the instantaneous anomalous Hall effect. Their cycle averages are given by line integrals in parameter space and reverse their sign when the handedness of the parametric driving is reversed. In systems with instantaneous time-reversal symmetry, only the contribution from the Christoffel symbols of the mixed-space quantum metric can survive. We demonstrate these features through model calculations for systems driven by axial phonons and spin precession.
\end{abstract}

\maketitle

\emph{Introduction---}
The Hall effect is one of the most important phenomena in condensed-matter
physics. Its deep connection to the quantum geometry and topology of matter
has been extensively explored~\cite{TKNN1982,XiaoChangNiu2010,GaoNagaosaNiXu2026}. It was recognized early that the intrinsic
anomalous Hall effect is associated with the Berry curvature~\cite{KarplusLuttinger1954,JungwirthNiuMacDonald2002,NagaosaRMP2010}. More recently,
the Berry-curvature dipole has been found to play an important role in the
nonlinear Hall effect~\cite{SodemannFu2015,Ma2019}. In addition to the Berry curvature, which is the
imaginary part of the quantum geometric tensor, the quantum metric, its real
part~\cite{ProvostVallee1980}, has also been proposed to have an important impact on electronic
transport properties~\cite{GaoYangNiu2014,GaoAnyuan2023,WangNaizhou2023,KaplanHolderYan2024}. The topological Hall effect, described by a real-space
Berry curvature generated by inhomogeneous magnetization, is
also known~\cite{BrunoDugaevTaillefumier2004,Neubauer2009}. Thus, the Hall effect is connected to the geometrical properties
of a variety of material systems and phase spaces.

The Hall effect is often associated with the time-reversal symmetry of the system. 
In the ordinary Hall
effect, time-reversal symmetry is broken by an applied magnetic field, whereas
in the anomalous Hall effect it is broken intrinsically by the magnetism of
the material~\cite{Hall1979,NagaosaRMP2010}. In the nonlinear Hall effect, dissipation can be interpreted as
effectively breaking time-reversal symmetry, thereby allowing a Hall response
to emerge~\cite{SodemannFu2015}.

\begin{figure}[t]
    \begin{center}
        \includegraphics[width=\columnwidth]{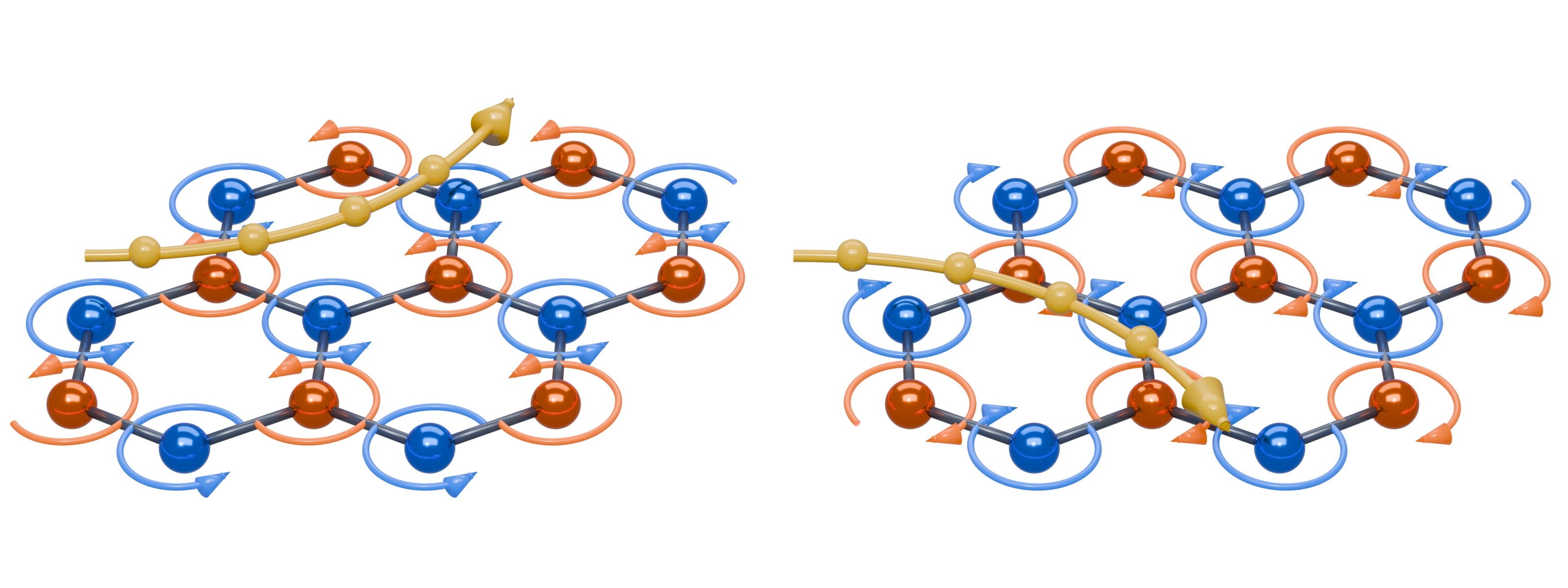}
        \caption{Concept of the parametrically driven Hall effect illustrated by axial phonons. Counterclockwise (left) and clockwise (right) lattice motion induce opposite cycle-averaged Hall responses.}
        \label{fig:Schematic}
    \end{center}
\end{figure}

In this Letter, we propose Hall effects enabled by time-reversal symmetry breaking due to parametric driving.
While Hall responses induced by
high-frequency periodic drives, such as circularly polarized light and coherent
phonons, have been discussed within the Floquet theory~\cite{OkaAoki2009,McIver2020,Hubener2018,Yaniv2026,Yao2026},
we focus here on the opposite limit of slow driving.
In our previous work~\cite{YoshidaYokoyama2025}, we predicted a Hall effect induced by temporal modulations; however, neither the explicit linear-response formula nor its detailed properties were addressed. 
A Hall response arising from the mixed real- and momentum-space quantum metric in spatially modulated systems has also been discussed recently~\cite{Maranzana2026}.
We use
the semiclassical theory of wave packets~\cite{ChangNiu1995,ChangNiu1996,SundaramNiu1999} and the Boltzmann equation in the
relaxation-time approximation. First, for general parameters, we derive a
Hall conductivity proportional to the time derivative of the parameters. We
find that the intrinsic contribution is described by Christoffel symbols
defined from a weighted quantum metric, whereas the contribution at first order in the relaxation time is described by a mixed-space Berry
curvature. As concrete models, we consider a two-dimensional system driven by
an axial phonon~\cite{ZhangNiu2015,ZhuEtAl2018,JuraschekSpaldin2019,JuraschekEtAl2025,SunEtAl2026} and a two-dimensional system in which electron spins on a
topological-insulator surface are driven by local spins. In both models, reversing the handedness of the drive--the rotation of the lattice or the precession of the spin--reverses the sign of the parametrically driven Hall response, as illustrated for the axial phonon in Fig.~\ref{fig:Schematic}.

\emph{General theory of the parametrically driven Hall effect---}
Consider a spatially uniform multiband Hamiltonian
$H(\bp,\blambda)$, where $\bp=\hbar\bm{k}$ is the crystal momentum, $\bm{k}$ is the Bloch wave vector, and $\blambda(t)=\blambda_0+\delta\bm{\lambda}(t)$ is a set of spatially uniform external parameters.
We assume that the bands are well separated and that the parameters vary slowly enough to justify a semiclassical wave-packet treatment. 
We assume that $\blambda(t)$ is externally controlled and neglect the backaction of the electrons on the parameters. 
Under these conditions, we calculate the Hall response to a uniform electric field $\bm E$ in the presence of a slow periodic modulation of $\blambda(t)$.

Let us denote the generalized
coordinates as $\bm{X}=(\bp,\blambda)$. 
In our previous work~\cite{YoshidaYokoyama2025}, we extended the semiclassical wave-packet formalism~\cite{SundaramNiu1999} to include the nonadiabatic corrections up to second order in $\hbar$ and showed that the Lagrangian of an electronic wave packet in the $n$th band can be expressed as~\cite{Ren2026,RenBarrero2026,YoshidaYokoyama2025}
\begin{equation}
 L_n=-\eps_n-\dot\bp\cdot\bm r
 +\hbar A^{nn}_{\mu}\dot X_\mu
 +\frac{\hbar^2}{2}G^{n}_{\mu\nu}\dot X_\mu\dot X_\nu .
 \label{eq:lagrangian}
\end{equation}
Here, $\eps_n$ is the energy of the $n$th band, including the electrostatic energy $-e\phi(\bm r)$ of the electron with charge $-e$, where $\bm E=-\nabla\phi$.
The resulting equations of motion of semiclassical wave packets are thus
\begin{equation}
 \begin{aligned}
 \dot r_a^n={}&\frac{\partial\eps_n}{\partial p_a}
 -\hbar\Omega^{n}_{a\mu}\dot X_\mu\\
 &+\hbar^2\Gamma^{n}_{a\mu\nu}\dot X_\mu\dot X_\nu
 +\hbar^2G^{n}_{a\mu}\ddot X_\mu,\\
 \dot p_a={}&-eE_a,
 \end{aligned}
\end{equation}
where the Berry connection $A^{mn}_{\mu}$, Berry curvature $\Omega^{n}_{\mu\nu}$~\cite{Berry1984,XiaoChangNiu2010}, weighted quantum metric $G^{n}_{\mu\nu}$~\cite{GaoYangNiu2014}, and the associated Christoffel symbol $\Gamma^{n}_{\mu\nu\rho}$ are defined as
\begin{align}
 A^{mn}_{\mu}&=\langle u_m|\ii\partial_{X_\mu}u_n\rangle,\label{eq:def_A}\\
 \Omega^{n}_{\mu\nu}&=-2\ImPart\sum_{m\ne n}A^{nm}_{\mu}A^{mn}_{\nu},\label{eq:def_Omega}\\
 G^{n}_{\mu\nu}&=2\RePart\sum_{m\ne n}
 \frac{A^{nm}_{\mu}A^{mn}_{\nu}}{\eps_m-\eps_n},\label{eq:def_G}\\
 \Gamma^{n}_{\mu\nu\rho}&=\frac{1}{2}
 (\partial_{X_\nu}G^{n}_{\mu\rho}+\partial_{X_\rho}G^{n}_{\mu\nu}-\partial_{X_\mu}G^{n}_{\nu\rho}).\label{eq:def_Gamma}
\end{align}
Hereafter, the indices $\mu,\nu,\rho$ run over both momentum and parameter coordinates, while the indices $a,b,c$ run only over momentum coordinates, $i,j,k$ run only over parameter coordinates, and summation over repeated indices within each range is implied.
The electric current density is given by
\begin{equation}
 j_a=-e\pnint D \dot r_a^n f_n(\bp,t),
\end{equation}
where $D$ is the phase-space measure correction and $f_n(\bp,t)$ is the nonequilibrium distribution in band $n$.
We define $\pnint=\sum_n\int\dd^dp/(2\pi\hbar)^d$, where the sum runs over all bands and $d$ is the dimension of momentum space.
For a spatially uniform electric field, $D=1$ to the order considered~\cite{MamedaYamamoto,Maranzana2026}.
We assume that the drive is slow enough for the distribution to remain close to instantaneous equilibrium.
In the relaxation-time approximation, $f_n$ satisfies
\begin{equation}
 \left(\partial_t+\dot p_a\partial_{p_a}\right)f_n
 =-\frac{f_n-f_{\mathrm{FD}}(\tilde{\eps}_n,t)}{\tau},
 \label{eq:Boltzmann}
\end{equation}
where $f_{\mathrm{FD}}(\epsilon,t)=\{\exp[(\epsilon-\mu(t))/(k_{\mathrm B}T)]+1\}^{-1}$ is the Fermi--Dirac function at fixed temperature $T$.
The corrected wave-packet energy is $\tilde{\eps}_n=\eps_n+\delta\eps_n$, with $\delta\eps_n=\hbar^2G^n_{\mu\nu}\dot X_\mu\dot X_\nu/2$~\cite{YoshidaYokoyama2025}.
Denoting the frequency of the parametric driving by $\omega$, we keep the terms of order $\hbar^2\omega E$ and $\hbar\tau\omega E$ in the current and drop those of order $\hbar^2\tau$, $\omega^2$, and $E^2$.
The current density contains field-independent pumping contributions~\cite{Thouless1983,Xiao2009}, which are not of interest here, and the first-order response to the electric field: $j_a=j_a^{\mathrm{pump}}+\sigma_{ab}E_b+\mathcal{O}(E^2)$. We antisymmetrize the conductivity tensor to obtain the Hall response $\sigma^{\mathrm H}_{ab}=(\sigma_{ab}-\sigma_{ba})/2$. We obtain (for details, see the Supplemental Material~\citeSM)
\begin{align}
    \sigma^{\mathrm H}_{ab}(t)&=\sigma^{\mathrm{AHE}}_{ab}+\sigma^{\mathrm{H},\Gamma}_{ab}+\sigma^{\mathrm{H},\Omega}_{ab}+\sigma^{\mathrm{H},f}_{ab},\label{eq:general_Hall_conductivity}\\
    \sigma^{\mathrm{AHE}}_{ab}&=-e^2\hbar\pnint f_{0n}\Omega^{n}_{ab},\label{eq:AHE}\\
    \sigma^{\mathrm{H},\Gamma}_{ab}&=\frac{3e^2\hbar^2}{2}\pnint f_{0n}
        \left(\Gamma^{n}_{abj}-\Gamma^{n}_{baj}
        \right)\dot\lambda_j,\label{eq:Hall_Gamma}\\
    \sigma^{\mathrm{H},\Omega}_{ab}&=\frac{e^2\tau\hbar}{2}\pnint f'_{0n}
        \left(
            \frac{\partial\eps_n}{\partial p_b}\Omega^{n}_{aj}
            -\frac{\partial\eps_n}{\partial p_a}\Omega^{n}_{bj}
        \right)\dot\lambda_j,\label{eq:Hall_Omega}\\
    \sigma^{\mathrm{H},f}_{ab}&=e^2\tau\hbar\pnint \partial_t f_{0n}\Omega^{n}_{ab}\label{eq:Hall_mu}.
\end{align}
Here, $f_{0n}=f_{\mathrm{FD}}(\eps_n,t)$ and $f'_{0n}=\left.\partial_\epsilon f_{\mathrm{FD}}(\epsilon,t)\right|_{\epsilon=\eps_n}$. Time derivatives of $f_{0n}$ in the conductivity formulas are taken at fixed $\bp$. Note that, apart from the first (anomalous Hall) term, all the terms come from the Fermi-surface contributions
and vanish for insulators; this also holds for the second term because 
$\Gamma^{n}_{abj}-\Gamma^{n}_{baj}=\partial_{b}G^{n}_{aj}-\partial_{a}G^{n}_{bj}$.
The factor $3/2$ in Eq.~\eqref{eq:Hall_Gamma} consists of the contribution $1$ from the anomalous velocity and $1/2$ from the wave-packet energy correction, which enters because we assume that the distribution relaxes toward the Fermi--Dirac function of the corrected wave-packet energy (see the Supplemental Material~\citeSM).
The first term is the anomalous Hall response at each time.
The second term $\sigma^{\mathrm{H},\Gamma}_{ab}$ is an additional intrinsic contribution 
that appears as a result of parametric driving at order $\mathcal{O}(\hbar^2)$. 
This term contains the Christoffel symbols defined in the mixed space of momentum and parameters. 
The third and fourth terms show the contributions at first order in the relaxation time $\tau$. 
These terms contain the mixed-space Berry curvature $\Omega^{n}_{aj}$ and the momentum-space Berry curvature $\Omega^{n}_{ab}$
and are of first order in $\hbar$ within the present truncation. 
The last term $\sigma^{\mathrm{H},f}$ shows the Hall effect induced by the time modulation of the distribution function. If we keep the electron number fixed, the chemical potential also changes with time, and we obtain $\partial_t f_{0n}=\dot{\mu}\,\partial f_{0n}/\partial\mu+\dot{\blambda}\cdot\nabla_{\blambda}f_{0n}$. Since $\Omega^{n}_{\mu\nu}$ is a closed two-form on the $(\bp,\blambda)$ space, the Bianchi identity $\partial_j\Omega^{n}_{ab}+\partial_a\Omega^{n}_{bj}+\partial_b\Omega^{n}_{ja}=0$ can be used to show
(see the Supplemental Material~\citeSM{} for details)
\begin{align}
    \sigma^{\mathrm{H},\tau}_{ab}&\coloneqq\sigma^{\mathrm{H},\Omega}_{ab}+\sigma^{\mathrm{H},f}_{ab}\nonumber\\
    &=-\tau\frac{\mathrm{d} \sigma^{\mathrm{AHE}}_{ab}}{\mathrm{d} t}-\tau\frac{3e^2\hbar}{2}\pnint f_{0n}
        \left(\partial_b\Omega^{n}_{aj}-\partial_a\Omega^{n}_{bj}\right)\dot\lambda_j.\label{eq:tau_1_another_form}
\end{align}
This decomposition is useful when we consider the cycle average of the Hall conductivities. Since the first term is the product of $\tau$ and the total time derivative of the anomalous Hall term, it does not contribute to the cycle average. Also, terms that contain $\dot{\lambda}$ can be written as integrals over parameter space after taking the cycle average $\langle\sigma_{ab}\rangle=\frac{\omega}{2\pi}\int_0^{\frac{2\pi}{\omega}}\dd t\,\sigma_{ab}$. Then, we have
\begin{align}
    \langle\sigma^{\mathrm{H},\Gamma}_{ab}\rangle&=\frac{3e^2\hbar^2\omega}{4\pi}\pnint \oint \mathrm{d}\lambda_j f_{0n}
        \left(\partial_{b}G^{n}_{aj}-\partial_{a}G^{n}_{bj}\right),\label{eq:Averaged_Gamma}\\
    \langle\sigma^{\mathrm{H},\tau}_{ab}\rangle&=-\frac{3e^2\hbar\tau\omega}{4\pi}\pnint \oint \mathrm{d}\lambda_j f_{0n}
        \left(\partial_{b}\Omega^{n}_{aj}-\partial_{a}\Omega^{n}_{bj}\right)\label{eq:Averaged_Omega},
\end{align}
where both quantities are expressed as integrals of the rotation of $G$ and $\Omega$, respectively.
Reversing the path in parameter space changes the sign of both line integrals but leaves the cycle-averaged anomalous Hall term unchanged.

Time-reversal symmetry of the driven Hamiltonian requires~\cite{kohlerDrivenQuantumTransport2005}
\begin{equation}
 H(\bp,\blambda(t_c+t))=\Theta H(-\bp,\blambda(t_c-t))\Theta^{-1},
\end{equation}
for all $t$ about some time origin $t_c$, where $\Theta$ is the time-reversal operator.
If all the parameters share the same time-reversal parity, this condition forces the directed area swept by $\blambda$ to vanish (see the Supplemental Material~\citeSM{} for details). Conversely, a drive enclosing a nonzero area in parameter space, such as circular lattice motion or spin precession, breaks time-reversal symmetry, leading to a nonzero cycle-averaged Hall response.
Let us also discuss constraints imposed by \emph{instantaneous} time-reversal symmetry at fixed $\blambda$:
\begin{equation}
 H(\bp,\blambda)=\Theta H(-\bp,\blambda)\Theta^{-1}.
\end{equation}
Under this instantaneous symmetry, $\eps_n$ and $\Omega^n_{aj}$ are even in momentum, whereas $\Omega^n_{ab}$ and $\partial_{p_a}\eps_n$ are odd.
Hence the first, third, and fourth terms in Eq.~\eqref{eq:general_Hall_conductivity} vanish upon momentum integration.
Only the intrinsic Christoffel term can survive because $\Gamma^n_{abj}$ is even in momentum.

\emph{Model calculations---}
We evaluate the Hall conductivities in 
Eq.~\eqref{eq:general_Hall_conductivity} for two metallic models. 
For the calculations, we assume that the chemical potentials of the systems are pinned externally and ignore the effects arising from the time variation of $\mu$. This does not change the cycle average.

\begin{figure}[t]
    \begin{center}
        \providecommand{\phononpaperdata}{../../data/phonon_paper}
\begin{tikzpicture}
\begin{scope}[x=0.62cm,y=0.62cm,local bounding box=schem]
\input{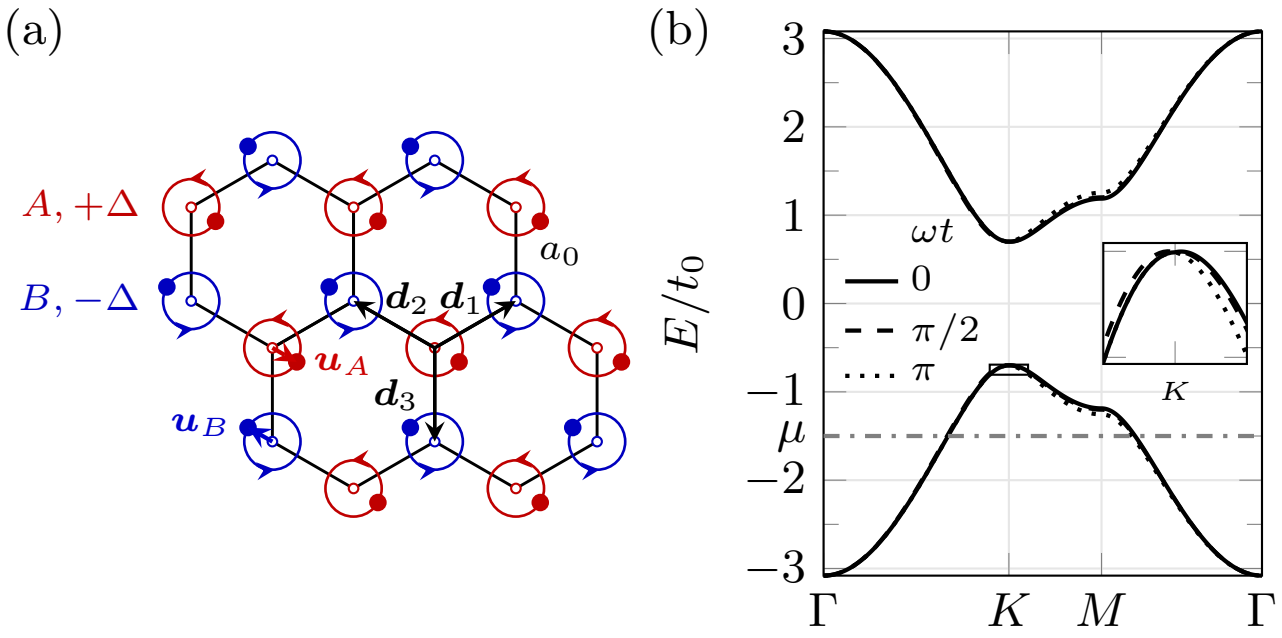}
\end{scope}
\begin{axis}[name=bandaxis,at={(schem.east)},anchor=outer west,xshift=0.1cm,width=2.9cm,height=3.6cm,scale only axis,xmin=0,xmax=5.7219938,ymin=-3.0805844,ymax=3.0805844,ylabel={$E/t_0$},xtick={0,2.4183992,3.6275987,5.7219938},xticklabels={$\Gamma$,$K$,$M$,$\Gamma$},ytick distance=1,minor y tick num=1,grid=major,grid style={gray!20},tick label style={font=\small},label style={font=\small},legend style={at={(0.03,0.5)},anchor=west,font=\scriptsize,draw=none,fill=none,inner sep=1pt,row sep=-1pt},legend image code/.code={\draw[mark repeat=2,mark phase=2,#1] plot coordinates {(0cm,0cm) (0.175cm,0cm) (0.35cm,0cm)};},legend cell align=left,clip=false]
\addplot[thick,solid,black,forget plot] table[col sep=comma,x=s,y=eps_lower_1]{\phononpaperdata/phonon_band_path.csv};
\addplot[thick,solid,black,forget plot] table[col sep=comma,x=s,y=eps_upper_1]{\phononpaperdata/phonon_band_path.csv};
\addplot[thick,dashed,black,forget plot] table[col sep=comma,x=s,y=eps_lower_2]{\phononpaperdata/phonon_band_path.csv};
\addplot[thick,dashed,black,forget plot] table[col sep=comma,x=s,y=eps_upper_2]{\phononpaperdata/phonon_band_path.csv};
\addplot[thick,dotted,black,forget plot] table[col sep=comma,x=s,y=eps_lower_3]{\phononpaperdata/phonon_band_path.csv};
\addplot[thick,dotted,black,forget plot] table[col sep=comma,x=s,y=eps_upper_3]{\phononpaperdata/phonon_band_path.csv};
\addplot[thick,gray,dashdotted,forget plot,domain=0:5.7219938,samples=2] {-1.5};
\node[anchor=east,font=\small,inner sep=0pt] at ([xshift=-3pt]axis cs:0,-1.5) {$\mu$};
\draw[black,line width=0.4pt] (axis cs:2.1683992,-0.80625649) rectangle (axis cs:2.6683992,-0.69215239);
\addlegendimage{empty legend}\addlegendentry{$\omega t$}
\addlegendimage{thick,solid,black}\addlegendentry{$0$}
\addlegendimage{thick,dashed,black}\addlegendentry{$\pi/2$}
\addlegendimage{thick,dotted,black}\addlegendentry{$\pi$}
\end{axis}
\begin{axis}[at={(bandaxis.south west)},anchor=south west,xshift=1.85cm,yshift=1.4cm,width=0.95cm,height=0.8cm,scale only axis,xmin=2.1683992,xmax=2.6683992,ymin=-0.80625649,ymax=-0.69215239,xtick={2.4183992},xticklabels={$K$},yticklabels={},xticklabel style={font=\tiny},ytick distance=0.1,axis background/.style={fill=white},tick align=inside]
\addplot[thick,solid,black] table[col sep=comma,x=s,y=eps_lower_1]{\phononpaperdata/phonon_band_path.csv};
\addplot[thick,dashed,black] table[col sep=comma,x=s,y=eps_lower_2]{\phononpaperdata/phonon_band_path.csv};
\addplot[thick,dotted,black] table[col sep=comma,x=s,y=eps_lower_3]{\phononpaperdata/phonon_band_path.csv};
\end{axis}
\node[anchor=north west,font=\small,inner sep=0pt] at (schem.west |- bandaxis.outer north) {(a)};
\node[anchor=north west,font=\small,inner sep=0pt] at (bandaxis.outer north west) {(b)};
\end{tikzpicture}
        \caption{Axial phonon model. (a) Schematic of the electronic tight-binding model on a honeycomb lattice with axial motion. (b) Energy band diagram of the model Hamiltonian at $\omega t=0$, $\pi/2$, and $\pi$.}
        \label{fig:model_band}
    \end{center}
\end{figure}

\emph{Circular lattice motion in a honeycomb metal---}
The first model is a two-dimensional honeycomb lattice with an axial motion of the two sublattice sites [Fig.~\ref{fig:model_band}(a)]. 
The nearest-neighbor hopping amplitudes are modified by the change in the distance between the two sites, which undergo 
circular motion in the plane with a relative phase difference of $\pi$. 
Following Refs.~\cite{SasakiSaito2008,HamadaMurakami2020}, we write the Hamiltonian as
\begin{align}
 H_{\mathrm{ph}}(\bk,\bu)&=
 \begin{pmatrix}\Delta&\gamma(\bk,\bu)\\
 \gamma^*(\bk,\bu)&-\Delta\end{pmatrix},\nonumber\\
 \gamma(\bk,\bu)&=\sum_{\ell=1}^3\left\{t_0-\left(\frac{\delta t_0}{a^2_0}\bd_{\ell}+\ii t_0\bk\right)\cdot\bu\right\}e^{-\ii\bk\cdot\bd_{\ell}}.
 \label{eq:phonon-model}
\end{align}
Here, $\pm\Delta$ are the on-site potentials on sublattices $A$ and $B$, $t_0$ is the hopping amplitude at equilibrium, $\delta t_0=-a_0\,\partial t_\ell/\partial|\bd_\ell|$ is the electron--lattice coupling, which gives the change $\delta t=\delta t_0u_0/a_0$ of the hopping amplitude at $|\bu|=u_0$ for a bond parallel to $\bu$, and $\bd_{1,2}=a_0(\pm\sqrt3/2,1/2)$ and
$\bd_3=a_0(0,-1)$ are the nearest-neighbor vectors with the bond length $a_0$. The relative sublattice displacement is
$\bu=\bu_B-\bu_A=-u_0(\cos\omega t,\zeta\sin\omega t)$. 
Here, $\zeta=\pm1$ determines the direction of the circular motion, and $u_0$ is the amplitude of the motion.
Note that the deformation also enters the Bloch phase because the electron orbitals move with the atoms; this produces the additional term $\ii t_0\bk\cdot\bu$ in Eq.~\eqref{eq:phonon-model}, which is absent in Refs.~\cite{SasakiSaito2008,HamadaMurakami2020}.
The Bloch basis is then time dependent, and the derivative with respect to $\bu$ should be replaced by a covariant derivative that includes the connection of this moving basis, which also keeps the quantum geometric quantities periodic in reciprocal space.
If instead the Bloch phase refers to the equilibrium positions, the cycle-averaged Hall conductivity changes quantitatively, but not qualitatively
(see the Supplemental Material~\citeSM{} for details and a comparison).
The band structure is slightly modified as $\omega t$ varies [Fig.~\ref{fig:model_band}(b)], 
and the system is gapped for the whole period.

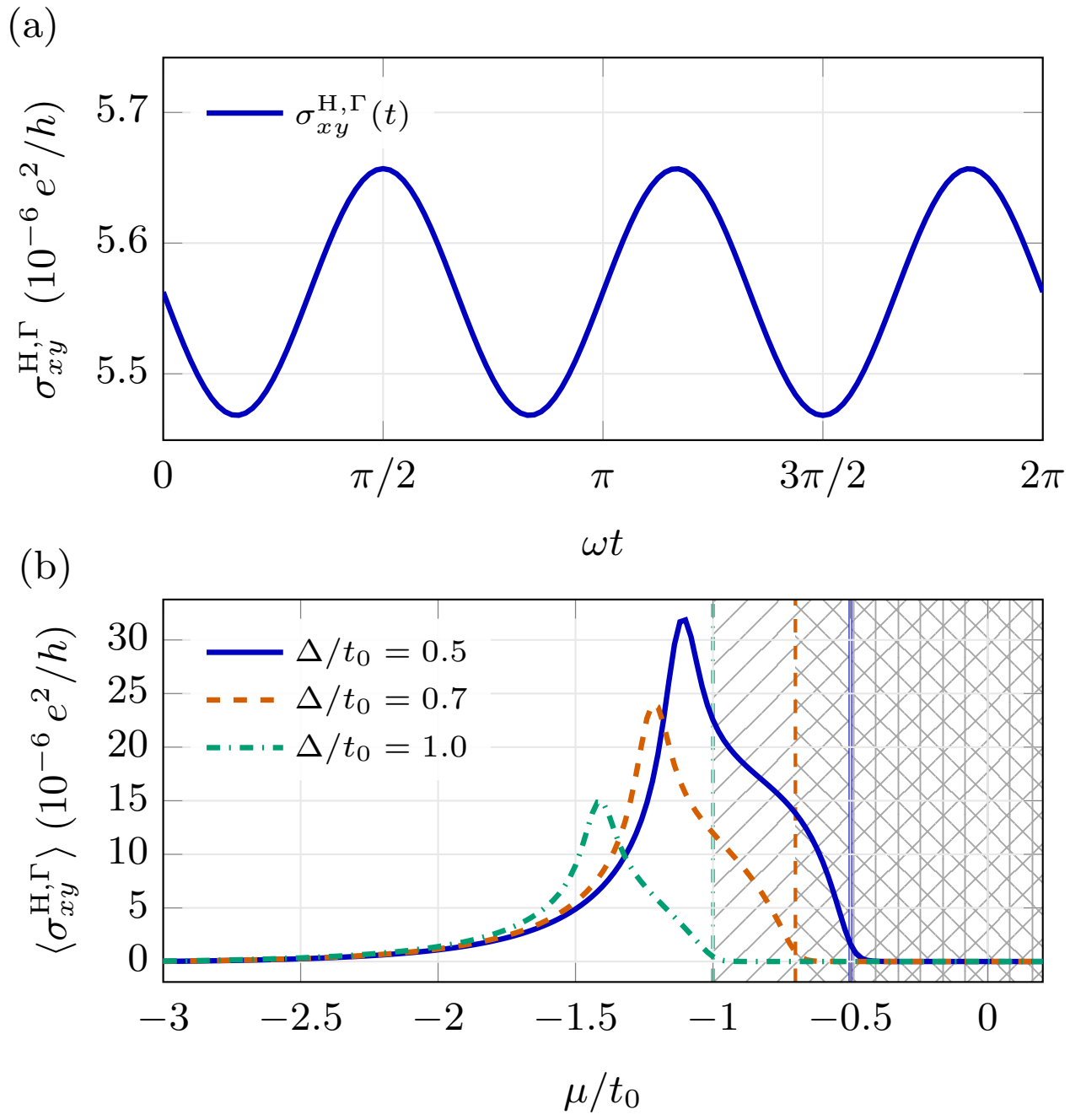
\begin{figure}[t]
    \begin{center}
        \providecommand{\phononpaperdata}{../../data/phonon_paper}
\definecolor{vermillion}{RGB}{213,94,0}
\definecolor{bluishgreen}{RGB}{0,158,115}
\begin{tikzpicture}
\begin{groupplot}[group style={group size=1 by 2,vertical sep=1.25cm},width=6.9cm,height=3cm,scale only axis,set layers,grid=major,grid style={gray!18},tick label style={font=\small},typeset ticklabels with strut,label style={font=\small},legend style={font=\scriptsize,draw=none,fill=white,fill opacity=0.88,text opacity=1},legend cell align=left,unbounded coords=jump]
\nextgroupplot[xmin=0,xmax=6.28318530718,ymin=5.4492585,ymax=5.7419459,xlabel={$\omega t$},ylabel={$\sigma^{\mathrm{H},\Gamma}_{xy}\;(10^{-6}\,e^2/h)$},xtick={0,1.57079632679,3.14159265359,4.71238898038,6.28318530718},xticklabels={$0$,$\pi/2$,$\pi$,$3\pi/2$,$2\pi$},legend style={at={(0.03,0.95)},anchor=north west}]
\addplot[blue!75!black,solid,line width=1.2pt] table[col sep=comma,x=omega_t,y=Gamma]{\phononpaperdata/phonon_conductivity_time_paper.csv};\addlegendentry{$\sigma^{\mathrm{H},\Gamma}_{xy}(t)$}
\nextgroupplot[xmin=-3,xmax=0.2,ymin=-1.9116563,ymax=33.772595,xlabel={$\mu/t_0$},ylabel={$\langle\sigma^{\mathrm{H},\Gamma}_{xy}\rangle\;(10^{-6}\,e^2/h)$},xtick distance=0.5,ytick distance=5,legend style={at={(0.03,0.95)},anchor=north west}]
\begin{pgfonlayer}{axis background}
\fill[pattern={Lines[angle=45,distance=5pt,line width=0.35pt]},pattern color=gray!70] (axis cs:-1,-1.9116563) rectangle (axis cs:0.2,33.772595);
\fill[pattern={Lines[angle=-45,distance=5pt,line width=0.35pt]},pattern color=gray!70] (axis cs:-0.7,-1.9116563) rectangle (axis cs:0.2,33.772595);
\fill[pattern={Lines[angle=90,distance=5pt,line width=0.35pt]},pattern color=gray!70] (axis cs:-0.5,-1.9116563) rectangle (axis cs:0.2,33.772595);
\draw[bluishgreen,dashdotted,line width=0.8pt] (axis cs:-1,-1.9116563) -- (axis cs:-1,33.772595);
\draw[vermillion,dashed,line width=0.8pt] (axis cs:-0.7,-1.9116563) -- (axis cs:-0.7,33.772595);
\draw[blue!75!black,solid,line width=0.8pt] (axis cs:-0.5,-1.9116563) -- (axis cs:-0.5,33.772595);
\end{pgfonlayer}
\addplot[blue!75!black,solid,line width=1.2pt] table[col sep=comma,x=mu_over_t0,y=sigma_over_unit,restrict expr to domain={\thisrow{delta}}{0.499:0.501}]{\phononpaperdata/phonon_conductivity_mu_paper.csv};
\addlegendentry{$\Delta/t_0=0.5$}
\addplot[vermillion,dashed,line width=1.2pt] table[col sep=comma,x=mu_over_t0,y=sigma_over_unit,restrict expr to domain={\thisrow{delta}}{0.699:0.701}]{\phononpaperdata/phonon_conductivity_mu_paper.csv};
\addlegendentry{$\Delta/t_0=0.7$}
\addplot[bluishgreen,dashdotted,line width=1.2pt] table[col sep=comma,x=mu_over_t0,y=sigma_over_unit,restrict expr to domain={\thisrow{delta}}{0.999:1.001}]{\phononpaperdata/phonon_conductivity_mu_paper.csv};
\addlegendentry{$\Delta/t_0=1.0$}
\end{groupplot}
\node[anchor=south west,font=\small,inner sep=0pt] at ([yshift=2pt]group c1r1.outer north west) {(a)};
\node[anchor=south west,font=\small,inner sep=0pt] at ([yshift=2pt]group c1r2.outer north west) {(b)};
\end{tikzpicture}
        \caption{(a) Nonzero Hall conductivity $\sigma^{\mathrm{H},\Gamma}_{xy}$ as a function of time. (b) Time-averaged Hall conductivity as a function of the chemical potential $\mu$ for various on-site potentials $\Delta$ (band gap $\simeq2\Delta$). The hatched regions, bounded by vertical lines in the line style of the corresponding curve, indicate the gap (at all times) for each value of $\Delta$.}
        \label{fig:Phonon_conductivity}
    \end{center}
\end{figure}

We plot the Christoffel term of the time-dependent Hall conductivity in Eq.~\eqref{eq:Hall_Gamma} in Fig.~\ref{fig:Phonon_conductivity}(a). Here, we use $t_0$ and $a_0$ as the units of energy and length, respectively, set $k_{\mathrm{B}}=1$, and take $\delta t=\delta t_0u_0/a_0=0.0237\,t_0$, $u_0=0.00704\,a_0$, $\hbar\omega=0.05\,t_0$, $\zeta=+1$, $\Delta=0.7\,t_0$, $\mu=-1.5\,t_0$, and temperature $T=0.02\,t_0$.
At fixed $\bu$, $H_{\mathrm{ph}}(\bk,\bu)=H_{\mathrm{ph}}^*(-\bk,\bu)$, so only $\sigma^{\mathrm{H},\Gamma}$ can be nonzero. 
Figure~\ref{fig:Phonon_conductivity}(b) plots the one-period time average of the Hall conductivity. When the chemical potential $\mu$ lies inside the gap, the Hall conductivity vanishes. 
The peak grows as the gap becomes smaller, but the analysis is restricted to the region within the assumed slow-modulation regime.
Chiral phonons in graphene have been observed experimentally, and their polarization can be controlled by strain, gating, and stacking~\cite{ChenEtAl2021,SonntagEtAl2021,ZhangEtAl2026}.
For the parameter values of graphene, $t_0=2.7$~eV and $a_0=1.42$~\AA~\cite{Pereira2009}, the amplitude $u_0$ corresponds to $0.01$~\AA, and $\langle\sigma^{\mathrm{H},\Gamma}_{xy}\rangle\simeq5.6\times10^{-6}e^2/h$ per spin at $\mu=-1.5t_0$, reaching $3\times10^{-5}e^2/h$ near the band edge for $\Delta=0.5t_0$.
Its sign reversal under $\zeta\to-\zeta$ allows it to be separated from $\zeta$-independent backgrounds by a differential measurement.

\begin{figure}
    \begin{center}
        \providecommand{\spinpaperdata}{../../data/spin_paper}
\begin{tikzpicture}
\begin{scope}[scale=0.85,local bounding box=schem]
\tikzset{>=stealth,line cap=round,line join=round,every node/.style={font=\scriptsize}}
% Oblique projection: x to the right, y into the page (upper right), z up.
\begin{scope}[x={(1cm,0cm)},y={(0.42cm,0.33cm)},z={(0cm,1cm)}]
% xy plane
\fill[gray!13] (1.55,-1.7,0) -- (1.55,1.7,0) -- (-1.55,1.7,0) -- (-1.55,-1.7,0) -- cycle;
\draw[gray!55,line width=0.4pt] (1.55,-1.7,0) -- (1.55,1.7,0) -- (-1.55,1.7,0) -- (-1.55,-1.7,0) -- cycle;
\begin{scope}[xshift=-0.5cm]
% axes
\draw[->,line width=0.5pt] (0,0,0) -- (-0.05,-1.05,0) node[anchor=east,inner sep=1pt] {$x$};
\draw[->,line width=0.5pt] (0,0,0) -- (2.0,0,0) node[anchor=south east,inner sep=1pt] {$y$};
\draw[->,line width=0.5pt] (0,0,0) -- (0,0,2.45) node[anchor=south,inner sep=1pt] {$z$};
% precession axis, cone and S(t)
\draw[dashed,gray!70!black,line width=0.5pt] (0,0,0) -- (1.6617009,0,1.6617009);
\draw[gray!60,line width=0.35pt] (0,0,0) -- (0.77274095,-0.2434337,1.7186074) (0,0,0) -- (1.0735406,0.6688286,1.4178078) (0,0,0) -- (1.4178078,-0.6688286,1.0735406);
\draw[red!70!black,line width=0.45pt] (1.7489592,0,0.74238914) -- (1.7478816,0.046550843,0.74346672) -- (1.7446535,0.092902347,0.74669482) -- (1.7392887,0.13885603,0.75205963) -- (1.7318102,0.18421511,0.75953817) -- (1.7222499,0.22878535,0.76909842) -- (1.7106489,0.2723759,0.78069944) -- (1.6970568,0.31480009,0.79429155) -- (1.6815318,0.35587626,0.80981655) -- (1.6641404,0.39542852,0.82720797) -- (1.644957,0.43328749,0.84639132) -- (1.6240639,0.46929105,0.86728446) -- (1.6015504,0.50328504,0.88979792) -- (1.5775131,0.53512388,0.9138353) -- (1.5520547,0.56467125,0.93929366) -- (1.5252844,0.5918006,0.966064) -- (1.4973167,0.61639577,0.99403166) -- (1.4682715,0.63835144,1.0230769) -- (1.438273,0.65757359,1.0530753) -- (1.4074499,0.67397991,1.0838985) -- (1.3759339,0.68750015,1.1154144) -- (1.3438602,0.6980764,1.1474881) -- (1.3113661,0.70566339,1.1799823) -- (1.2785906,0.71022861,1.2127578) -- (1.2456742,0.71175253,1.2456742) -- (1.2127578,0.71022861,1.2785906) -- (1.1799823,0.70566339,1.3113661) -- (1.1474881,0.6980764,1.3438602) -- (1.1154144,0.68750015,1.3759339) -- (1.0838985,0.67397991,1.4074499) -- (1.0530753,0.65757359,1.438273) -- (1.0230769,0.63835144,1.4682715) -- (0.99403166,0.61639577,1.4973167) -- (0.966064,0.5918006,1.5252844) -- (0.93929366,0.56467125,1.5520547) -- (0.9138353,0.53512388,1.5775131) -- (0.88979792,0.50328504,1.6015504) -- (0.86728446,0.46929105,1.6240639) -- (0.84639132,0.43328749,1.644957) -- (0.82720797,0.39542852,1.6641404) -- (0.80981655,0.35587626,1.6815318) -- (0.79429155,0.31480009,1.6970568) -- (0.78069944,0.2723759,1.7106489) -- (0.76909842,0.22878535,1.7222499) -- (0.75953817,0.18421511,1.7318102) -- (0.75205963,0.13885603,1.7392887) -- (0.74669482,0.092902347,1.7446535) -- (0.74346672,0.046550843,1.7478816) -- (0.74238914,8.7164545e-17,1.7489592) -- (0.74346672,-0.046550843,1.7478816) -- (0.74669482,-0.092902347,1.7446535) -- (0.75205963,-0.13885603,1.7392887) -- (0.75953817,-0.18421511,1.7318102) -- (0.76909842,-0.22878535,1.7222499) -- (0.78069944,-0.2723759,1.7106489) -- (0.79429155,-0.31480009,1.6970568) -- (0.80981655,-0.35587626,1.6815318) -- (0.82720797,-0.39542852,1.6641404) -- (0.84639132,-0.43328749,1.644957) -- (0.86728446,-0.46929105,1.6240639) -- (0.88979792,-0.50328504,1.6015504) -- (0.9138353,-0.53512388,1.5775131) -- (0.93929366,-0.56467125,1.5520547) -- (0.966064,-0.5918006,1.5252844) -- (0.99403166,-0.61639577,1.4973167) -- (1.0230769,-0.63835144,1.4682715) -- (1.0530753,-0.65757359,1.438273) -- (1.0838985,-0.67397991,1.4074499) -- (1.1154144,-0.68750015,1.3759339) -- (1.1474881,-0.6980764,1.3438602) -- (1.1799823,-0.70566339,1.3113661) -- (1.2127578,-0.71022861,1.2785906) -- (1.2456742,-0.71175253,1.2456742) -- (1.2785906,-0.71022861,1.2127578) -- (1.3113661,-0.70566339,1.1799823) -- (1.3438602,-0.6980764,1.1474881) -- (1.3759339,-0.68750015,1.1154144) -- (1.4074499,-0.67397991,1.0838985) -- (1.438273,-0.65757359,1.0530753) -- (1.4682715,-0.63835144,1.0230769) -- (1.4973167,-0.61639577,0.99403166) -- (1.5252844,-0.5918006,0.966064) -- (1.5520547,-0.56467125,0.93929366) -- (1.5775131,-0.53512388,0.9138353) -- (1.6015504,-0.50328504,0.88979792) -- (1.6240639,-0.46929105,0.86728446) -- (1.644957,-0.43328749,0.84639132) -- (1.6641404,-0.39542852,0.82720797) -- (1.6815318,-0.35587626,0.80981655) -- (1.6970568,-0.31480009,0.79429155) -- (1.7106489,-0.2723759,0.78069944) -- (1.7222499,-0.22878535,0.76909842) -- (1.7318102,-0.18421511,0.75953817) -- (1.7392887,-0.13885603,0.75205963) -- (1.7446535,-0.092902347,0.74669482) -- (1.7478816,-0.046550843,0.74346672) -- (1.7489592,-1.7432909e-16,0.74238914);
\draw[->,red!70!black,line width=0.6pt] (1.6015504,0.50328504,0.88979792) -- (1.5779473,0.53458467,0.91340103) -- (1.5529708,0.56367472,0.93837752) -- (1.5267242,0.59043495,0.96462416) -- (1.4993159,0.61475474,0.99203244) -- (1.4708593,0.6365336,1.0204891) -- (1.4414719,0.65568148,1.0498765) -- (1.4112752,0.67211925,1.0800732) -- (1.380394,0.68577898,1.1109544) -- (1.348956,0.69660419,1.1423924) -- (1.3170911,0.70455015,1.1742573) -- (1.284931,0.70958401,1.2064173) -- (1.2526087,0.71168496,1.2387397) -- (1.2202577,0.71084433,1.2710907) -- (1.1880117,0.70706559,1.3033366) -- (1.1560041,0.70036435,1.3353442) -- (1.1243671,0.69076832,1.3669812) -- (1.0932316,0.67831715,1.3981168) -- (1.0627261,0.66306231,1.4286223) -- (1.0329767,0.64506686,1.4583716);
\node[red!70!black,anchor=south,inner sep=2.5pt] at (1.0735406,0.6688286,1.4178078) {$\zeta$};
\draw[->,red!75!black,very thick] (0,0,0) -- (1.7186074,0.2434337,0.77274095) node[anchor=west,inner sep=1.5pt] {$\boldsymbol S(t)$};
% angles
\draw[line width=0.4pt] (0,0,0.8) -- (0.033059979,0,0.79931661) -- (0.066063476,0,0.79726759) -- (0.098954105,0,0.79385646) -- (0.13167567,0,0.78908904) -- (0.16417227,0,0.78297348) -- (0.19638839,0,0.77552021) -- (0.22826898,0,0.76674199) -- (0.25975958,0,0.75665379) -- (0.29080638,0,0.74527287) -- (0.32135634,0,0.73261866) -- (0.35135727,0,0.71871279) -- (0.38075791,0,0.703579) -- (0.40950804,0,0.68724316) -- (0.43755853,0,0.66973318) -- (0.46486145,0,0.65107897) -- (0.49137017,0,0.63131241) -- (0.51703939,0,0.61046725) -- (0.54182526,0,0.58857913) -- (0.56568542,0,0.56568542);
\node at (0.4018176,0,0.97007351) {$\alpha$};
\draw[line width=0.4pt] (0.91923882,0,0.91923882) -- (0.94882509,0.01551723,0.88853259) -- (0.97725537,0.031015555,0.85674382) -- (1.004495,0.046476092,0.82391124) -- (1.0305108,0.061880005,0.79007485) -- (1.0552711,0.077208527,0.75527588) -- (1.0787458,0.092442982,0.71955672) -- (1.1009061,0.10756481,0.68296089) -- (1.1217251,0.12255559,0.64553298) -- (1.1411775,0.13739705,0.60731859) -- (1.1592396,0.15207111,0.56836427) -- (1.1758893,0.1665599,0.52871749);
\node at (1.2723962,0.10115381,0.87936106) {$\theta$};
\end{scope}
\end{scope}
\end{scope}
\begin{axis}[name=bandaxis,at={(schem.east)},anchor=outer west,xshift=0.05cm,width=3.1cm,height=3.6cm,scale only axis,xmin=-1.5,xmax=1.5,ymin=-1.6570376,ymax=2.1070376,xlabel={$v_Fp_y/\varepsilon_0$},ylabel={$E/\varepsilon_0$},ytick distance=1,minor y tick num=1,grid=major,grid style={gray!20},tick label style={font=\small},label style={font=\small},xlabel style={yshift=2pt},legend style={at={(0.03,0.5)},anchor=west,font=\scriptsize,draw=none,fill=none,inner sep=1pt,row sep=-1pt},legend image code/.code={\draw[#1] (0cm,0cm) -- (0.35cm,0cm);},legend cell align=left,clip=false]
\addplot[thick,solid,black,forget plot] table[col sep=comma,x=k,y=eps_lower_1]{\spinpaperdata/spin_bands.csv};
\addplot[thick,solid,black,forget plot] table[col sep=comma,x=k,y=eps_upper_1]{\spinpaperdata/spin_bands.csv};
\addplot[thick,dashed,black,forget plot] table[col sep=comma,x=k,y=eps_lower_2]{\spinpaperdata/spin_bands.csv};
\addplot[thick,dashed,black,forget plot] table[col sep=comma,x=k,y=eps_upper_2]{\spinpaperdata/spin_bands.csv};
\addplot[thick,dotted,black,forget plot] table[col sep=comma,x=k,y=eps_lower_3]{\spinpaperdata/spin_bands.csv};
\addplot[thick,dotted,black,forget plot] table[col sep=comma,x=k,y=eps_upper_3]{\spinpaperdata/spin_bands.csv};
\addplot[thick,gray,dashdotted,forget plot,domain=-1.5:1.5,samples=2] {-0.5};
\node[anchor=east,font=\small,inner sep=0pt] at ([xshift=-3pt]axis cs:-1.5,-0.5) {$\mu$};
\addlegendimage{empty legend}\addlegendentry{$\omega t$}
\addlegendimage{thick,solid,black}\addlegendentry{$0$}
\addlegendimage{thick,dashed,black}\addlegendentry{$\pi/2$}
\addlegendimage{thick,dotted,black}\addlegendentry{$\pi$}
\end{axis}
\node[anchor=north west,font=\small,inner sep=0pt] at (schem.west |- bandaxis.outer north) {(a)};
\node[anchor=north west,font=\small,inner sep=0pt] at (bandaxis.outer north west) {(b)};
\end{tikzpicture}
        \caption{ (a) Schematic illustration of the electron model coupled to the spin precession on the surface of a topological insulator. (b) Energy band structure of the model.}
        \label{fig:spin_model}
    \end{center}
\end{figure}
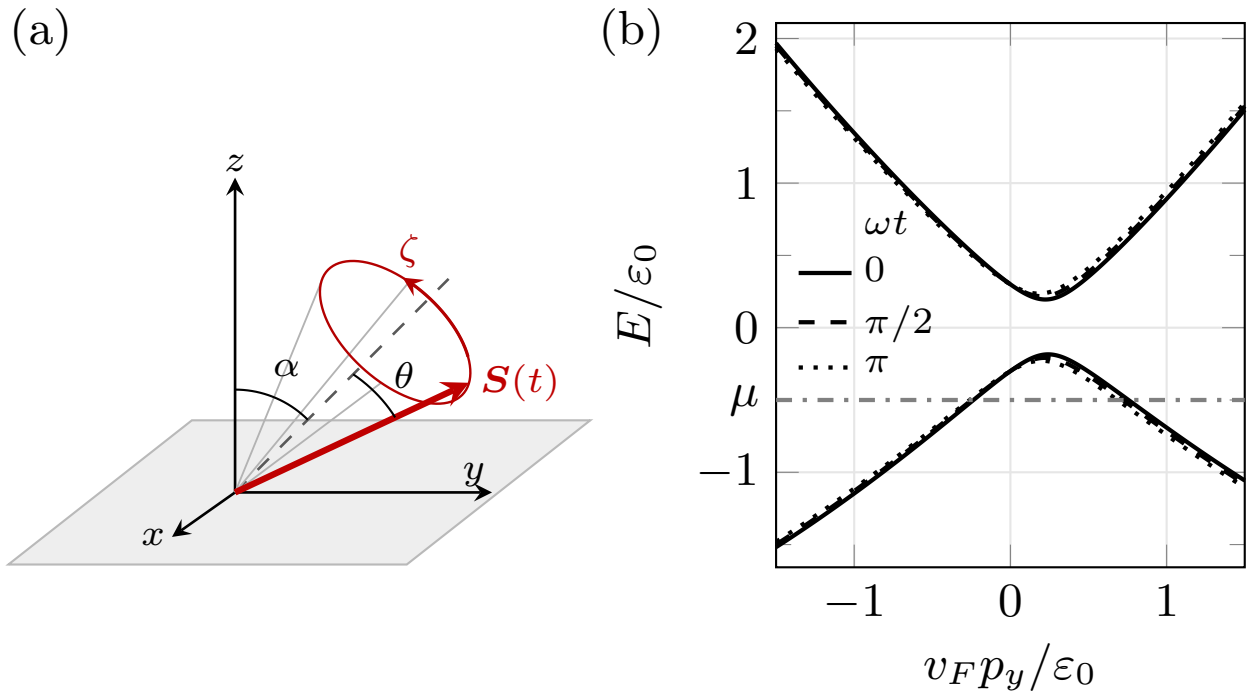

\emph{Precessing spin on a topological-insulator surface---}
Next, we consider an effective model of the spin-momentum-locked Dirac electrons on the surface of a topological insulator exchange-coupled to a precessing localized spin~\cite{HasanKane2010,GarateFranz2010,YokoyamaZangNagaosa2010,TserkovnyakLoss2012,NogueiraEremin2012,Ueda2012} [Fig.~\ref{fig:spin_model}(a)].
Such a setup is realized in heterostructures of topological insulators and magnetic insulators, in which the surface Dirac electrons are exchange coupled to the adjacent magnetic layer through the magnetic proximity effect~\cite{GrutterHe2021,BhattacharyyaEtAl2021,LiuHesjedal2023,YaoEtAl2021}.
The effective model can be written as 
\begin{align}
    H(\bp,\bS)=d_0(\bp)\sigma_0+\bm{h}(\bp,\bS)\cdot\bm{\sigma},
\end{align}
where
\begin{align}
    d_0(\bp)&=\eta(p_x^2+p_y^2),\\
    \bm{h}(\bp,\bS)&=v_F(\hat{\bm z}\times\bp)+J\bS.
\end{align}
Here, $\hat{\bm{z}}=(0,0,1)^T$, $\sigma_0$ is the $2\times2$ identity matrix, $\bm{\sigma}$ is the vector of Pauli matrices for the spin of the itinerant electron, $\eta$ is the coefficient of the quadratic term, $v_F$ is the Fermi velocity of the surface Dirac electrons, $J$ is the exchange coupling, and $\bm{S}(t)$ with constant $|\bm{S}|=S_0$ is the localized spin, which precesses around an axis tilted by an angle $\alpha$ from the $z$ axis (perpendicular to the surface).
If $\alpha=0$, the continuous rotational symmetry around the $z$ axis makes the system invariant under continuous time translation, and all conductivities become constant in time. We assume $\bS(t)=S_0R(\alpha)\left(\sin\theta\cos\omega t,\zeta\sin\theta\sin\omega t,\cos\theta\right)^T$, where $S_0=|\bS|$ is the magnitude of the localized spin, $R(\alpha)$ is a rotation around an axis perpendicular to the $z$ axis, $\theta$ is the precession angle, and $\zeta=\pm1$ denotes the handedness of the precession. 
The exchange field breaks instantaneous time-reversal symmetry, so all four terms in Eq.~\eqref{eq:general_Hall_conductivity} are allowed. 

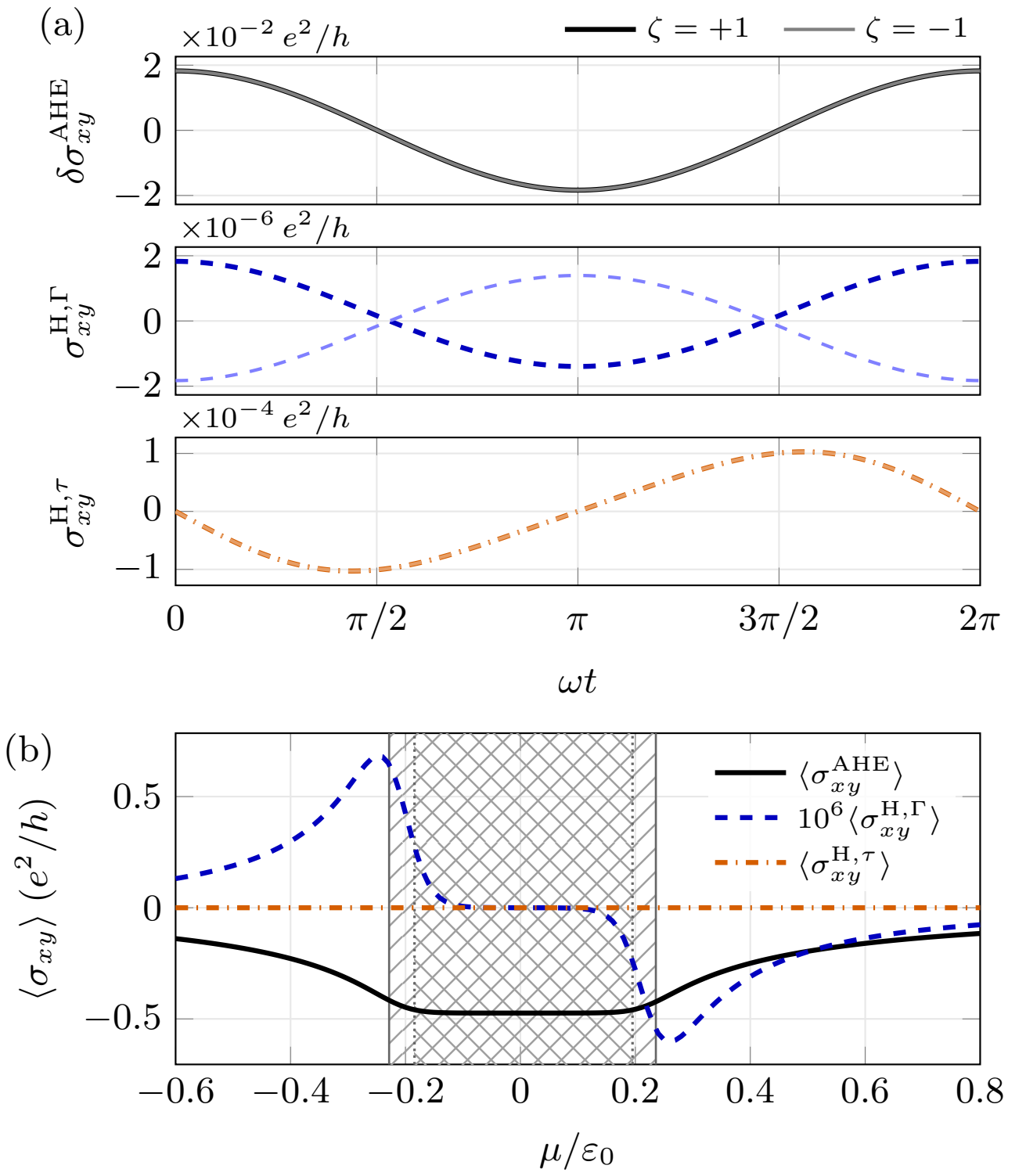
\begin{figure}[t]
    \begin{center}
        \providecommand{\spinpaperdata}{../../data/spin_paper}
\definecolor{vermillion}{RGB}{213,94,0}
\begin{tikzpicture}
\begin{axis}[name=p-dAHE,width=6.8cm,height=1.25cm,scale only axis,xmin=0,xmax=6.28318530718,xtick={0,1.57079632679,3.14159265359,4.71238898038,6.28318530718},grid=major,grid style={gray!18},tick label style={font=\small},label style={font=\small},ylabel style={yshift=-2pt},max space between ticks=14,clip mode=individual,ymin=-2.2759143,ymax=2.2637712,xticklabels={},legend style={at={(1,1.02)},anchor=south east,font=\scriptsize,draw=none,fill=none,inner sep=0.5pt,/tikz/every even column/.append style={column sep=0.2cm}},legend columns=2,ylabel={$\delta\sigma^{\rm AHE}_{xy}$}]
\addplot[black,solid,line width=1.2pt] table[col sep=comma,x=omega_t,y=dAHE]{\spinpaperdata/spin_conductivity_time.csv};
\addlegendentry{$\zeta=+1$}
\addplot[black!50,solid,line width=0.8pt] table[col sep=comma,x=omega_t,y=dAHE_r]{\spinpaperdata/spin_conductivity_time.csv};
\addlegendentry{$\zeta=-1$}
\node[anchor=south west,font=\scriptsize,inner sep=0.5pt] at (rel axis cs:0,1) {$\times10^{-2}\,e^2/h$};
\end{axis}
\begin{axis}[name=p-Gamma,at={(p-dAHE.south west)},anchor=north west,yshift=-0.36cm,width=6.8cm,height=1.25cm,scale only axis,xmin=0,xmax=6.28318530718,xtick={0,1.57079632679,3.14159265359,4.71238898038,6.28318530718},grid=major,grid style={gray!18},tick label style={font=\small},label style={font=\small},ylabel style={yshift=-2pt},max space between ticks=14,clip mode=individual,ymin=-2.2674939,ymax=2.2674939,xticklabels={},ylabel={$\sigma^{\mathrm{H},\Gamma}_{xy}$}]
% \addplot[gray,densely dotted,thin,domain=0:6.28318530718,samples=2] {0.1891292};
% \addplot[gray!55,densely dotted,thin,domain=0:6.28318530718,samples=2] {-0.1891292};
\addplot[blue!75!black,dashed,line width=1.2pt] table[col sep=comma,x=omega_t,y=Gamma]{\spinpaperdata/spin_conductivity_time.csv};
\addplot[blue!50,dashed,line width=0.8pt] table[col sep=comma,x=omega_t,y=Gamma_r]{\spinpaperdata/spin_conductivity_time.csv};
\node[anchor=south west,font=\scriptsize,inner sep=0.5pt] at (rel axis cs:0,1) {$\times10^{-6}\,e^2/h$};
\end{axis}
\begin{axis}[name=p-Omega,at={(p-Gamma.south west)},anchor=north west,yshift=-0.36cm,width=6.8cm,height=1.25cm,scale only axis,xmin=0,xmax=6.28318530718,xtick={0,1.57079632679,3.14159265359,4.71238898038,6.28318530718},grid=major,grid style={gray!18},tick label style={font=\small},label style={font=\small},ylabel style={yshift=-2pt},max space between ticks=14,clip mode=individual,ymin=-1.2750764,ymax=1.2750764,xticklabels={$0$,$\pi/2$,$\pi$,$3\pi/2$,$2\pi$},typeset ticklabels with strut,xlabel={$\omega t$},ylabel={$\sigma^{\mathrm{H},\tau}_{xy}$}]
\addplot[vermillion,dashdotted,line width=1.2pt] table[col sep=comma,x=omega_t,y=Omega]{\spinpaperdata/spin_conductivity_time.csv};
\addplot[vermillion!60,dashdotted,line width=0.8pt] table[col sep=comma,x=omega_t,y=Omega_r]{\spinpaperdata/spin_conductivity_time.csv};
\node[anchor=south west,font=\scriptsize,inner sep=0.5pt] at (rel axis cs:0,1) {$\times10^{-4}\,e^2/h$};
\end{axis}
\begin{axis}[name=p-mu,at={(p-Omega.south west)},anchor=north west,yshift=-1.25cm,width=6.8cm,height=2.8cm,scale only axis,xmin=-0.6,xmax=0.8,ymin=-0.70469375,ymax=0.78497364,xtick distance=0.2,grid=major,grid style={gray!18},tick label style={font=\small},label style={font=\small},xlabel={$\mu/\varepsilon_0$},ylabel={$\langle\sigma_{xy}\rangle\;(e^2/h)$},legend style={at={(0.97,0.97)},anchor=north east,font=\scriptsize,draw=none,fill=white,fill opacity=0.85,text opacity=1,inner sep=1pt,row sep=-1pt},legend cell align=left]
\fill[pattern={Lines[angle=45,distance=4pt,line width=0.45pt]},pattern color=gray!75] (axis cs:-0.2284684,-0.70469375) rectangle (axis cs:0.235696,0.78497364);
\fill[pattern={Lines[angle=-45,distance=4pt,line width=0.45pt]},pattern color=gray!75] (axis cs:-0.1842873,-0.70469375) rectangle (axis cs:0.19509095,0.78497364);
\draw[gray!80!black,line width=0.5pt] (axis cs:-0.2284684,-0.70469375) -- (axis cs:-0.2284684,0.78497364) (axis cs:0.235696,-0.70469375) -- (axis cs:0.235696,0.78497364);
\draw[gray!80!black,densely dotted,line width=0.6pt] (axis cs:-0.1842873,-0.70469375) -- (axis cs:-0.1842873,0.78497364) (axis cs:0.19509095,-0.70469375) -- (axis cs:0.19509095,0.78497364);
\addplot[black,solid,line width=1.2pt] table[col sep=comma,x=mu,y=AHE]{\spinpaperdata/spin_conductivity_mu.csv};\addlegendentry{$\langle\sigma^{\rm AHE}_{xy}\rangle$}
\addplot[blue!75!black,dashed,line width=1.2pt] table[col sep=comma,x=mu,y=Gamma_scaled]{\spinpaperdata/spin_conductivity_mu.csv};\addlegendentry{$10^{6}\langle\sigma^{\mathrm{H},\Gamma}_{xy}\rangle$}
\addplot[vermillion,dashdotted,line width=1.2pt] table[col sep=comma,x=mu,y=Omega]{\spinpaperdata/spin_conductivity_mu.csv};\addlegendentry{$\langle\sigma^{\mathrm{H},\tau}_{xy}\rangle$}
\end{axis}
\node[anchor=north west,font=\small,inner sep=0pt] at (p-dAHE.outer north west) {(a)};
\node[anchor=north west,font=\small,inner sep=0pt] at (p-mu.outer north west) {(b)};
\end{tikzpicture}
        \caption{(a) Time-dependent Hall conductivities for $\mu/\varepsilon_0=-0.5$ with $\zeta = +1$ (dark, thick) and $\zeta=-1$ (light, thin). The upper panel shows $\delta\sigma^{\mathrm{AHE}}_{xy}(t)=\sigma^{\mathrm{AHE}}_{xy}(t)-\langle\sigma^{\mathrm{AHE}}_{xy}\rangle$, with $\langle\sigma^{\mathrm{AHE}}_{xy}\rangle\simeq-0.1747\,e^2/h$. While $\sigma^{\mathrm{H},\Gamma}_{xy}$ changes its sign upon reversal of $\zeta$,
        the other two terms are independent of $\zeta$ for the present precession trajectory. 
        (b) Cycle-averaged Hall conductivities for $\zeta=+1$. 
        The single (cross) hatching bounded by the solid (dotted) vertical lines indicates the range of $\mu$ that lies in the gap at some time (at all times) of the period.}
        \label{fig:spin_conductivity}
    \end{center}
\end{figure}

Figure~\ref{fig:spin_conductivity} shows the results of the numerical calculation, where we use a reference energy $\varepsilon_0$ as the unit of energy and take $\eta=0.1\,v_F^2/\varepsilon_0$, $JS_0=0.3\,\varepsilon_0$, $\alpha=\pi/4$, $\theta=0.1$, $\hbar\omega=10^{-3}\varepsilon_0$, $\tau=20\,\hbar/\varepsilon_0$, $T=0.02\,\varepsilon_0$ (with $k_{\mathrm{B}}=1$), and $\mu=-0.5\,\varepsilon_0$ (Fig.~\ref{fig:spin_conductivity} (a)). The momentum integral cutoff is set to be $|\bp-\bp_0|\le4\varepsilon_0/v_F$ with $\bp_0=(J/v_F)\hat{\bm z}\times\bS$ the shifted Dirac point.
When the system is insulating, the instantaneous anomalous Hall conductivity approaches the half-quantized value $\mp1/2$ of the massive Dirac model~\cite{QiHughesZhang2008}. 
On the other hand, the cycle average of $\sigma^{\mathrm{H},\Gamma}$ approaches zero in the insulating regime and changes its sign when the handedness $\zeta$ is reversed. 
Its value, $\langle\sigma^{\mathrm{H},\Gamma}_{xy}\rangle\simeq1.9\times10^{-7}e^2/h$, which corresponds to $\hbar\omega=0.1$~meV for $\varepsilon_0=0.1$~eV, is much smaller than $\langle\sigma^{\mathrm{AHE}}_{xy}\rangle$ but can be isolated as the $\zeta$-odd part. 
In addition, $\sigma^{\mathrm{H},\tau}_{xy}\neq0$ for general $t$, but its cycle average vanishes. Since the total time derivative of the anomalous Hall term in Eq.~\eqref{eq:tau_1_another_form} does not contribute to the cycle average, the Bianchi identity gives $\langle\sigma^{\mathrm{H},\tau}_{xy}\rangle\propto \oint\mathrm{d}\lambda_j F_j(\blambda)$ with the momentum-integrated quantity $F_j=\pnint f_{0n}\partial_j\Omega^{n}_{p_xp_y}$, which vanishes by Stokes' theorem if the two-form $\mathrm{d}F$ vanishes on a surface bounded by the path (see the Supplemental Material~\citeSM{} for details).
In the present model, after the momentum integration, this two-form is proportional to $\mathrm{d}|\bp_0|^2\wedge\mathrm{d}S_z$, which vanishes identically on the sphere $|\bS|=S_0$. 

\emph{Summary---}
In this Letter, we derived Hall effects induced by parametric driving. Using the semiclassical wave-packet theory and the Boltzmann equation in the constant-relaxation-time approximation, we obtained the instantaneous anomalous Hall term and three drive-induced Hall conductivities: a Christoffel term, which originates from the nonadiabatic correction to the semiclassical theory, a term from the Berry curvature in the mixed phase space of momentum and parameters, and a term from the modulation of the distribution function. Instantaneous time-reversal symmetry isolates the Christoffel term. The one-cycle averages of the Christoffel and Berry-curvature terms have a geometric meaning: they are given by line integrals along the closed path in the parameter space, which reduce to the directed area swept by the parameters for small loops (see the Supplemental Material~\citeSM{}). They change sign when the handedness of the parametric driving is reversed. This feature is a unique signature of the Hall effects proposed here. We also found that these two terms can be expressed as rotations of the weighted quantum metric and the Berry curvature in the mixed space, respectively. This feature allows us to distinguish them even in systems with broken instantaneous time-reversal symmetry, which offers a possibility for future experimental identification.

\emph{Acknowledgements}. H. Y. is supported by Japan Society for the Promotion of Science (JSPS) KAKENHI Grant No. JP24KJ1109 and by MEXT Initiative to Establish Next-generation Novel Integrated Circuits Centers (X-NICS) Grant No. JPJ011438. T. Y. is supported by Japan Society for the Promotion of Science (JSPS) KAKENHI Grant No. JP25K07221.

% Include the reference cited only in the SM in the main bibliography in both versions.
\nocite{LihmPark2021}
\bibliography{EGCh.bib}

%apsrev4-2.bst 2019-01-14 (MD) hand-edited version of apsrev4-1.bst
%Control: key (0)
%Control: author (8) initials jnrlst
%Control: editor formatted (1) identically to author
%Control: production of article title (0) allowed
%Control: page (0) single
%Control: year (1) truncated
%Control: production of eprint (0) enabled
\begin{thebibliography}{57}%
\makeatletter
\providecommand \@ifxundefined [1]{%
 \@ifx{#1\undefined}
}%
\providecommand \@ifnum [1]{%
 \ifnum #1\expandafter \@firstoftwo
 \else \expandafter \@secondoftwo
 \fi
}%
\providecommand \@ifx [1]{%
 \ifx #1\expandafter \@firstoftwo
 \else \expandafter \@secondoftwo
 \fi
}%
\providecommand \natexlab [1]{#1}%
\providecommand \enquote  [1]{``#1''}%
\providecommand \bibnamefont  [1]{#1}%
\providecommand \bibfnamefont [1]{#1}%
\providecommand \citenamefont [1]{#1}%
\providecommand \href@noop [0]{\@secondoftwo}%
\providecommand \href [0]{\begingroup \@sanitize@url \@href}%
\providecommand \@href[1]{\@@startlink{#1}\@@href}%
\providecommand \@@href[1]{\endgroup#1\@@endlink}%
\providecommand \@sanitize@url [0]{\catcode `\\12\catcode `\$12\catcode
  `\&12\catcode `\#12\catcode `\^12\catcode `\_12\catcode `\%12\relax}%
\providecommand \@@startlink[1]{}%
\providecommand \@@endlink[0]{}%
\providecommand \url  [0]{\begingroup\@sanitize@url \@url }%
\providecommand \@url [1]{\endgroup\@href {#1}{\urlprefix }}%
\providecommand \urlprefix  [0]{URL }%
\providecommand \Eprint [0]{\href }%
\providecommand \doibase [0]{https://doi.org/}%
\providecommand \selectlanguage [0]{\@gobble}%
\providecommand \bibinfo  [0]{\@secondoftwo}%
\providecommand \bibfield  [0]{\@secondoftwo}%
\providecommand \translation [1]{[#1]}%
\providecommand \BibitemOpen [0]{}%
\providecommand \bibitemStop [0]{}%
\providecommand \bibitemNoStop [0]{.\EOS\space}%
\providecommand \EOS [0]{\spacefactor3000\relax}%
\providecommand \BibitemShut  [1]{\csname bibitem#1\endcsname}%
\let\auto@bib@innerbib\@empty
%</preamble>
\bibitem [{\citenamefont {Thouless}\ \emph {et~al.}(1982)\citenamefont
  {Thouless}, \citenamefont {Kohmoto}, \citenamefont {Nightingale},\ and\
  \citenamefont {den Nijs}}]{TKNN1982}%
  \BibitemOpen
  \bibfield  {author} {\bibinfo {author} {\bibfnamefont {D.~J.}\ \bibnamefont
  {Thouless}}, \bibinfo {author} {\bibfnamefont {M.}~\bibnamefont {Kohmoto}},
  \bibinfo {author} {\bibfnamefont {M.~P.}\ \bibnamefont {Nightingale}},\ and\
  \bibinfo {author} {\bibfnamefont {M.}~\bibnamefont {den Nijs}},\ }\bibfield
  {title} {\bibinfo {title} {Quantized {H}all conductance in a two-dimensional
  periodic potential},\ }\href {https://doi.org/10.1103/PhysRevLett.49.405}
  {\bibfield  {journal} {\bibinfo  {journal} {Phys. Rev. Lett.}\ }\textbf
  {\bibinfo {volume} {49}},\ \bibinfo {pages} {405} (\bibinfo {year}
  {1982})}\BibitemShut {NoStop}%
\bibitem [{\citenamefont {Xiao}\ \emph {et~al.}(2010)\citenamefont {Xiao},
  \citenamefont {Chang},\ and\ \citenamefont {Niu}}]{XiaoChangNiu2010}%
  \BibitemOpen
  \bibfield  {author} {\bibinfo {author} {\bibfnamefont {D.}~\bibnamefont
  {Xiao}}, \bibinfo {author} {\bibfnamefont {M.-C.}\ \bibnamefont {Chang}},\
  and\ \bibinfo {author} {\bibfnamefont {Q.}~\bibnamefont {Niu}},\ }\bibfield
  {title} {\bibinfo {title} {{B}erry phase effects on electronic properties},\
  }\href {https://doi.org/10.1103/RevModPhys.82.1959} {\bibfield  {journal}
  {\bibinfo  {journal} {Rev. Mod. Phys.}\ }\textbf {\bibinfo {volume} {82}},\
  \bibinfo {pages} {1959} (\bibinfo {year} {2010})}\BibitemShut {NoStop}%
\bibitem [{\citenamefont {Gao}\ \emph {et~al.}(2026)\citenamefont {Gao},
  \citenamefont {Nagaosa}, \citenamefont {Ni},\ and\ \citenamefont
  {Xu}}]{GaoNagaosaNiXu2026}%
  \BibitemOpen
  \bibfield  {author} {\bibinfo {author} {\bibfnamefont {A.}~\bibnamefont
  {Gao}}, \bibinfo {author} {\bibfnamefont {N.}~\bibnamefont {Nagaosa}},
  \bibinfo {author} {\bibfnamefont {N.}~\bibnamefont {Ni}},\ and\ \bibinfo
  {author} {\bibfnamefont {S.-Y.}\ \bibnamefont {Xu}},\ }\bibfield  {title}
  {\bibinfo {title} {Quantum geometry phenomena in condensed matter systems},\
  }\href {https://doi.org/10.1103/f78t-ky69} {\bibfield  {journal} {\bibinfo
  {journal} {Rev. Mod. Phys.}\ }\textbf {\bibinfo {volume} {98}},\ \bibinfo
  {pages} {035005} (\bibinfo {year} {2026})}\BibitemShut {NoStop}%
\bibitem [{\citenamefont {Karplus}\ and\ \citenamefont
  {Luttinger}(1954)}]{KarplusLuttinger1954}%
  \BibitemOpen
  \bibfield  {author} {\bibinfo {author} {\bibfnamefont {R.}~\bibnamefont
  {Karplus}}\ and\ \bibinfo {author} {\bibfnamefont {J.~M.}\ \bibnamefont
  {Luttinger}},\ }\bibfield  {title} {\bibinfo {title} {{H}all effect in
  ferromagnetics},\ }\href {https://doi.org/10.1103/PhysRev.95.1154} {\bibfield
   {journal} {\bibinfo  {journal} {Phys. Rev.}\ }\textbf {\bibinfo {volume}
  {95}},\ \bibinfo {pages} {1154} (\bibinfo {year} {1954})}\BibitemShut
  {NoStop}%
\bibitem [{\citenamefont {Jungwirth}\ \emph {et~al.}(2002)\citenamefont
  {Jungwirth}, \citenamefont {Niu},\ and\ \citenamefont
  {MacDonald}}]{JungwirthNiuMacDonald2002}%
  \BibitemOpen
  \bibfield  {author} {\bibinfo {author} {\bibfnamefont {T.}~\bibnamefont
  {Jungwirth}}, \bibinfo {author} {\bibfnamefont {Q.}~\bibnamefont {Niu}},\
  and\ \bibinfo {author} {\bibfnamefont {A.~H.}\ \bibnamefont {MacDonald}},\
  }\bibfield  {title} {\bibinfo {title} {Anomalous {H}all effect in
  ferromagnetic semiconductors},\ }\href
  {https://doi.org/10.1103/PhysRevLett.88.207208} {\bibfield  {journal}
  {\bibinfo  {journal} {Phys. Rev. Lett.}\ }\textbf {\bibinfo {volume} {88}},\
  \bibinfo {pages} {207208} (\bibinfo {year} {2002})}\BibitemShut {NoStop}%
\bibitem [{\citenamefont {Nagaosa}\ \emph {et~al.}(2010)\citenamefont
  {Nagaosa}, \citenamefont {Sinova}, \citenamefont {Onoda}, \citenamefont
  {MacDonald},\ and\ \citenamefont {Ong}}]{NagaosaRMP2010}%
  \BibitemOpen
  \bibfield  {author} {\bibinfo {author} {\bibfnamefont {N.}~\bibnamefont
  {Nagaosa}}, \bibinfo {author} {\bibfnamefont {J.}~\bibnamefont {Sinova}},
  \bibinfo {author} {\bibfnamefont {S.}~\bibnamefont {Onoda}}, \bibinfo
  {author} {\bibfnamefont {A.~H.}\ \bibnamefont {MacDonald}},\ and\ \bibinfo
  {author} {\bibfnamefont {N.~P.}\ \bibnamefont {Ong}},\ }\bibfield  {title}
  {\bibinfo {title} {Anomalous {H}all effect},\ }\href
  {https://doi.org/10.1103/RevModPhys.82.1539} {\bibfield  {journal} {\bibinfo
  {journal} {Rev. Mod. Phys.}\ }\textbf {\bibinfo {volume} {82}},\ \bibinfo
  {pages} {1539} (\bibinfo {year} {2010})}\BibitemShut {NoStop}%
\bibitem [{\citenamefont {Sodemann}\ and\ \citenamefont
  {Fu}(2015)}]{SodemannFu2015}%
  \BibitemOpen
  \bibfield  {author} {\bibinfo {author} {\bibfnamefont {I.}~\bibnamefont
  {Sodemann}}\ and\ \bibinfo {author} {\bibfnamefont {L.}~\bibnamefont {Fu}},\
  }\bibfield  {title} {\bibinfo {title} {Quantum nonlinear {H}all effect
  induced by {B}erry curvature dipole in time-reversal invariant materials},\
  }\href {https://doi.org/10.1103/PhysRevLett.115.216806} {\bibfield  {journal}
  {\bibinfo  {journal} {Phys. Rev. Lett.}\ }\textbf {\bibinfo {volume} {115}},\
  \bibinfo {pages} {216806} (\bibinfo {year} {2015})}\BibitemShut {NoStop}%
\bibitem [{\citenamefont {Ma}\ \emph {et~al.}(2019)\citenamefont {Ma},
  \citenamefont {Xu}, \citenamefont {Shen}, \citenamefont {MacNeill},
  \citenamefont {Fatemi}, \citenamefont {Chang}, \citenamefont {Mier~Valdivia},
  \citenamefont {Wu}, \citenamefont {Du}, \citenamefont {Hsu}, \citenamefont
  {Fang}, \citenamefont {Gibson}, \citenamefont {Watanabe}, \citenamefont
  {Taniguchi}, \citenamefont {Cava}, \citenamefont {Kaxiras}, \citenamefont
  {Lu}, \citenamefont {Lin}, \citenamefont {Fu}, \citenamefont {Gedik},\ and\
  \citenamefont {Jarillo-Herrero}}]{Ma2019}%
  \BibitemOpen
  \bibfield  {author} {\bibinfo {author} {\bibfnamefont {Q.}~\bibnamefont
  {Ma}}, \bibinfo {author} {\bibfnamefont {S.-Y.}\ \bibnamefont {Xu}}, \bibinfo
  {author} {\bibfnamefont {H.}~\bibnamefont {Shen}}, \bibinfo {author}
  {\bibfnamefont {D.}~\bibnamefont {MacNeill}}, \bibinfo {author}
  {\bibfnamefont {V.}~\bibnamefont {Fatemi}}, \bibinfo {author} {\bibfnamefont
  {T.-R.}\ \bibnamefont {Chang}}, \bibinfo {author} {\bibfnamefont {A.~M.}\
  \bibnamefont {Mier~Valdivia}}, \bibinfo {author} {\bibfnamefont
  {S.}~\bibnamefont {Wu}}, \bibinfo {author} {\bibfnamefont {Z.}~\bibnamefont
  {Du}}, \bibinfo {author} {\bibfnamefont {C.-H.}\ \bibnamefont {Hsu}},
  \bibinfo {author} {\bibfnamefont {S.}~\bibnamefont {Fang}}, \bibinfo {author}
  {\bibfnamefont {Q.~D.}\ \bibnamefont {Gibson}}, \bibinfo {author}
  {\bibfnamefont {K.}~\bibnamefont {Watanabe}}, \bibinfo {author}
  {\bibfnamefont {T.}~\bibnamefont {Taniguchi}}, \bibinfo {author}
  {\bibfnamefont {R.~J.}\ \bibnamefont {Cava}}, \bibinfo {author}
  {\bibfnamefont {E.}~\bibnamefont {Kaxiras}}, \bibinfo {author} {\bibfnamefont
  {H.-Z.}\ \bibnamefont {Lu}}, \bibinfo {author} {\bibfnamefont
  {H.}~\bibnamefont {Lin}}, \bibinfo {author} {\bibfnamefont {L.}~\bibnamefont
  {Fu}}, \bibinfo {author} {\bibfnamefont {N.}~\bibnamefont {Gedik}},\ and\
  \bibinfo {author} {\bibfnamefont {P.}~\bibnamefont {Jarillo-Herrero}},\
  }\bibfield  {title} {\bibinfo {title} {Observation of the nonlinear {H}all
  effect under time-reversal-symmetric conditions},\ }\href
  {https://doi.org/10.1038/s41586-018-0807-6} {\bibfield  {journal} {\bibinfo
  {journal} {Nature}\ }\textbf {\bibinfo {volume} {565}},\ \bibinfo {pages}
  {337} (\bibinfo {year} {2019})}\BibitemShut {NoStop}%
\bibitem [{\citenamefont {Provost}\ and\ \citenamefont
  {Vall{\'e}e}(1980)}]{ProvostVallee1980}%
  \BibitemOpen
  \bibfield  {author} {\bibinfo {author} {\bibfnamefont {J.~P.}\ \bibnamefont
  {Provost}}\ and\ \bibinfo {author} {\bibfnamefont {G.}~\bibnamefont
  {Vall{\'e}e}},\ }\bibfield  {title} {\bibinfo {title} {{R}iemannian structure
  on manifolds of quantum states},\ }\href {https://doi.org/10.1007/BF02193559}
  {\bibfield  {journal} {\bibinfo  {journal} {Commun. Math. Phys.}\ }\textbf
  {\bibinfo {volume} {76}},\ \bibinfo {pages} {289} (\bibinfo {year}
  {1980})}\BibitemShut {NoStop}%
\bibitem [{\citenamefont {Gao}\ \emph {et~al.}(2014)\citenamefont {Gao},
  \citenamefont {Yang},\ and\ \citenamefont {Niu}}]{GaoYangNiu2014}%
  \BibitemOpen
  \bibfield  {author} {\bibinfo {author} {\bibfnamefont {Y.}~\bibnamefont
  {Gao}}, \bibinfo {author} {\bibfnamefont {S.~A.}\ \bibnamefont {Yang}},\ and\
  \bibinfo {author} {\bibfnamefont {Q.}~\bibnamefont {Niu}},\ }\bibfield
  {title} {\bibinfo {title} {Field induced positional shift of {B}loch
  electrons and its dynamical implications},\ }\href
  {https://doi.org/10.1103/PhysRevLett.112.166601} {\bibfield  {journal}
  {\bibinfo  {journal} {Phys. Rev. Lett.}\ }\textbf {\bibinfo {volume} {112}},\
  \bibinfo {pages} {166601} (\bibinfo {year} {2014})}\BibitemShut {NoStop}%
\bibitem [{\citenamefont {Gao}\ \emph {et~al.}(2023)\citenamefont {Gao},
  \citenamefont {Liu}, \citenamefont {Qiu}, \citenamefont {Ghosh},
  \citenamefont {Trevisan}, \citenamefont {Onishi}, \citenamefont {Hu},
  \citenamefont {Qian}, \citenamefont {Tien}, \citenamefont {Chen},
  \citenamefont {Huang}, \citenamefont {B{\'e}rub{\'e}}, \citenamefont {Li},
  \citenamefont {Tzschaschel}, \citenamefont {Dinh}, \citenamefont {Sun},
  \citenamefont {Ho}, \citenamefont {Lien}, \citenamefont {Singh},
  \citenamefont {Watanabe}, \citenamefont {Taniguchi}, \citenamefont {Bell},
  \citenamefont {Lin}, \citenamefont {Chang}, \citenamefont {Du}, \citenamefont
  {Bansil}, \citenamefont {Fu}, \citenamefont {Ni}, \citenamefont {Orth},
  \citenamefont {Ma},\ and\ \citenamefont {Xu}}]{GaoAnyuan2023}%
  \BibitemOpen
  \bibfield  {author} {\bibinfo {author} {\bibfnamefont {A.}~\bibnamefont
  {Gao}}, \bibinfo {author} {\bibfnamefont {Y.-F.}\ \bibnamefont {Liu}},
  \bibinfo {author} {\bibfnamefont {J.-X.}\ \bibnamefont {Qiu}}, \bibinfo
  {author} {\bibfnamefont {B.}~\bibnamefont {Ghosh}}, \bibinfo {author}
  {\bibfnamefont {T.~V.}\ \bibnamefont {Trevisan}}, \bibinfo {author}
  {\bibfnamefont {Y.}~\bibnamefont {Onishi}}, \bibinfo {author} {\bibfnamefont
  {C.}~\bibnamefont {Hu}}, \bibinfo {author} {\bibfnamefont {T.}~\bibnamefont
  {Qian}}, \bibinfo {author} {\bibfnamefont {H.-J.}\ \bibnamefont {Tien}},
  \bibinfo {author} {\bibfnamefont {S.-W.}\ \bibnamefont {Chen}}, \bibinfo
  {author} {\bibfnamefont {M.}~\bibnamefont {Huang}}, \bibinfo {author}
  {\bibfnamefont {D.}~\bibnamefont {B{\'e}rub{\'e}}}, \bibinfo {author}
  {\bibfnamefont {H.}~\bibnamefont {Li}}, \bibinfo {author} {\bibfnamefont
  {C.}~\bibnamefont {Tzschaschel}}, \bibinfo {author} {\bibfnamefont
  {T.}~\bibnamefont {Dinh}}, \bibinfo {author} {\bibfnamefont {Z.}~\bibnamefont
  {Sun}}, \bibinfo {author} {\bibfnamefont {S.-C.}\ \bibnamefont {Ho}},
  \bibinfo {author} {\bibfnamefont {S.-W.}\ \bibnamefont {Lien}}, \bibinfo
  {author} {\bibfnamefont {B.}~\bibnamefont {Singh}}, \bibinfo {author}
  {\bibfnamefont {K.}~\bibnamefont {Watanabe}}, \bibinfo {author}
  {\bibfnamefont {T.}~\bibnamefont {Taniguchi}}, \bibinfo {author}
  {\bibfnamefont {D.~C.}\ \bibnamefont {Bell}}, \bibinfo {author}
  {\bibfnamefont {H.}~\bibnamefont {Lin}}, \bibinfo {author} {\bibfnamefont
  {T.-R.}\ \bibnamefont {Chang}}, \bibinfo {author} {\bibfnamefont {C.~R.}\
  \bibnamefont {Du}}, \bibinfo {author} {\bibfnamefont {A.}~\bibnamefont
  {Bansil}}, \bibinfo {author} {\bibfnamefont {L.}~\bibnamefont {Fu}}, \bibinfo
  {author} {\bibfnamefont {N.}~\bibnamefont {Ni}}, \bibinfo {author}
  {\bibfnamefont {P.~P.}\ \bibnamefont {Orth}}, \bibinfo {author}
  {\bibfnamefont {Q.}~\bibnamefont {Ma}},\ and\ \bibinfo {author}
  {\bibfnamefont {S.-Y.}\ \bibnamefont {Xu}},\ }\bibfield  {title} {\bibinfo
  {title} {Quantum metric nonlinear {H}all effect in a topological
  antiferromagnetic heterostructure},\ }\href
  {https://doi.org/10.1126/science.adf1506} {\bibfield  {journal} {\bibinfo
  {journal} {Science}\ }\textbf {\bibinfo {volume} {381}},\ \bibinfo {pages}
  {181} (\bibinfo {year} {2023})}\BibitemShut {NoStop}%
\bibitem [{\citenamefont {Wang}\ \emph {et~al.}(2023)\citenamefont {Wang},
  \citenamefont {Kaplan}, \citenamefont {Zhang}, \citenamefont {Holder},
  \citenamefont {Cao}, \citenamefont {Wang}, \citenamefont {Zhou},
  \citenamefont {Zhou}, \citenamefont {Jiang}, \citenamefont {Zhang},
  \citenamefont {Ru}, \citenamefont {Cai}, \citenamefont {Watanabe},
  \citenamefont {Taniguchi}, \citenamefont {Yan},\ and\ \citenamefont
  {Gao}}]{WangNaizhou2023}%
  \BibitemOpen
  \bibfield  {author} {\bibinfo {author} {\bibfnamefont {N.}~\bibnamefont
  {Wang}}, \bibinfo {author} {\bibfnamefont {D.}~\bibnamefont {Kaplan}},
  \bibinfo {author} {\bibfnamefont {Z.}~\bibnamefont {Zhang}}, \bibinfo
  {author} {\bibfnamefont {T.}~\bibnamefont {Holder}}, \bibinfo {author}
  {\bibfnamefont {N.}~\bibnamefont {Cao}}, \bibinfo {author} {\bibfnamefont
  {A.}~\bibnamefont {Wang}}, \bibinfo {author} {\bibfnamefont {X.}~\bibnamefont
  {Zhou}}, \bibinfo {author} {\bibfnamefont {F.}~\bibnamefont {Zhou}}, \bibinfo
  {author} {\bibfnamefont {Z.}~\bibnamefont {Jiang}}, \bibinfo {author}
  {\bibfnamefont {C.}~\bibnamefont {Zhang}}, \bibinfo {author} {\bibfnamefont
  {S.}~\bibnamefont {Ru}}, \bibinfo {author} {\bibfnamefont {H.}~\bibnamefont
  {Cai}}, \bibinfo {author} {\bibfnamefont {K.}~\bibnamefont {Watanabe}},
  \bibinfo {author} {\bibfnamefont {T.}~\bibnamefont {Taniguchi}}, \bibinfo
  {author} {\bibfnamefont {B.}~\bibnamefont {Yan}},\ and\ \bibinfo {author}
  {\bibfnamefont {W.}~\bibnamefont {Gao}},\ }\bibfield  {title} {\bibinfo
  {title} {Quantum-metric-induced nonlinear transport in a topological
  antiferromagnet},\ }\href {https://doi.org/10.1038/s41586-023-06363-3}
  {\bibfield  {journal} {\bibinfo  {journal} {Nature}\ }\textbf {\bibinfo
  {volume} {621}},\ \bibinfo {pages} {487} (\bibinfo {year}
  {2023})}\BibitemShut {NoStop}%
\bibitem [{\citenamefont {Kaplan}\ \emph {et~al.}(2024)\citenamefont {Kaplan},
  \citenamefont {Holder},\ and\ \citenamefont {Yan}}]{KaplanHolderYan2024}%
  \BibitemOpen
  \bibfield  {author} {\bibinfo {author} {\bibfnamefont {D.}~\bibnamefont
  {Kaplan}}, \bibinfo {author} {\bibfnamefont {T.}~\bibnamefont {Holder}},\
  and\ \bibinfo {author} {\bibfnamefont {B.}~\bibnamefont {Yan}},\ }\bibfield
  {title} {\bibinfo {title} {Unification of nonlinear anomalous {H}all effect
  and nonreciprocal magnetoresistance in metals by the quantum geometry},\
  }\href {https://doi.org/10.1103/PhysRevLett.132.026301} {\bibfield  {journal}
  {\bibinfo  {journal} {Phys. Rev. Lett.}\ }\textbf {\bibinfo {volume} {132}},\
  \bibinfo {pages} {026301} (\bibinfo {year} {2024})}\BibitemShut {NoStop}%
\bibitem [{\citenamefont {Bruno}\ \emph {et~al.}(2004)\citenamefont {Bruno},
  \citenamefont {Dugaev},\ and\ \citenamefont
  {Taillefumier}}]{BrunoDugaevTaillefumier2004}%
  \BibitemOpen
  \bibfield  {author} {\bibinfo {author} {\bibfnamefont {P.}~\bibnamefont
  {Bruno}}, \bibinfo {author} {\bibfnamefont {V.~K.}\ \bibnamefont {Dugaev}},\
  and\ \bibinfo {author} {\bibfnamefont {M.}~\bibnamefont {Taillefumier}},\
  }\bibfield  {title} {\bibinfo {title} {Topological {H}all effect and {B}erry
  phase in magnetic nanostructures},\ }\href
  {https://doi.org/10.1103/PhysRevLett.93.096806} {\bibfield  {journal}
  {\bibinfo  {journal} {Phys. Rev. Lett.}\ }\textbf {\bibinfo {volume} {93}},\
  \bibinfo {pages} {096806} (\bibinfo {year} {2004})}\BibitemShut {NoStop}%
\bibitem [{\citenamefont {Neubauer}\ \emph {et~al.}(2009)\citenamefont
  {Neubauer}, \citenamefont {Pfleiderer}, \citenamefont {Binz}, \citenamefont
  {Rosch}, \citenamefont {Ritz}, \citenamefont {Niklowitz},\ and\ \citenamefont
  {B{\"o}ni}}]{Neubauer2009}%
  \BibitemOpen
  \bibfield  {author} {\bibinfo {author} {\bibfnamefont {A.}~\bibnamefont
  {Neubauer}}, \bibinfo {author} {\bibfnamefont {C.}~\bibnamefont
  {Pfleiderer}}, \bibinfo {author} {\bibfnamefont {B.}~\bibnamefont {Binz}},
  \bibinfo {author} {\bibfnamefont {A.}~\bibnamefont {Rosch}}, \bibinfo
  {author} {\bibfnamefont {R.}~\bibnamefont {Ritz}}, \bibinfo {author}
  {\bibfnamefont {P.~G.}\ \bibnamefont {Niklowitz}},\ and\ \bibinfo {author}
  {\bibfnamefont {P.}~\bibnamefont {B{\"o}ni}},\ }\bibfield  {title} {\bibinfo
  {title} {Topological {H}all effect in the {A} phase of {MnSi}},\ }\href
  {https://doi.org/10.1103/PhysRevLett.102.186602} {\bibfield  {journal}
  {\bibinfo  {journal} {Phys. Rev. Lett.}\ }\textbf {\bibinfo {volume} {102}},\
  \bibinfo {pages} {186602} (\bibinfo {year} {2009})}\BibitemShut {NoStop}%
\bibitem [{\citenamefont {Hall}(1879)}]{Hall1979}%
  \BibitemOpen
  \bibfield  {author} {\bibinfo {author} {\bibfnamefont {E.~H.}\ \bibnamefont
  {Hall}},\ }\bibfield  {title} {\bibinfo {title} {On a new action of the
  magnet on electric currents},\ }\href {http://www.jstor.org/stable/2369245}
  {\bibfield  {journal} {\bibinfo  {journal} {Am. J. Math.}\ }\textbf {\bibinfo
  {volume} {2}},\ \bibinfo {pages} {287} (\bibinfo {year} {1879})}\BibitemShut
  {NoStop}%
\bibitem [{\citenamefont {Oka}\ and\ \citenamefont {Aoki}(2009)}]{OkaAoki2009}%
  \BibitemOpen
  \bibfield  {author} {\bibinfo {author} {\bibfnamefont {T.}~\bibnamefont
  {Oka}}\ and\ \bibinfo {author} {\bibfnamefont {H.}~\bibnamefont {Aoki}},\
  }\bibfield  {title} {\bibinfo {title} {Photovoltaic {H}all effect in
  graphene},\ }\href {https://doi.org/10.1103/PhysRevB.79.081406} {\bibfield
  {journal} {\bibinfo  {journal} {Phys. Rev. B}\ }\textbf {\bibinfo {volume}
  {79}},\ \bibinfo {pages} {081406(R)} (\bibinfo {year} {2009})}\BibitemShut
  {NoStop}%
\bibitem [{\citenamefont {McIver}\ \emph {et~al.}(2020)\citenamefont {McIver},
  \citenamefont {Schulte}, \citenamefont {Stein}, \citenamefont {Matsuyama},
  \citenamefont {Jotzu}, \citenamefont {Meier},\ and\ \citenamefont
  {Cavalleri}}]{McIver2020}%
  \BibitemOpen
  \bibfield  {author} {\bibinfo {author} {\bibfnamefont {J.~W.}\ \bibnamefont
  {McIver}}, \bibinfo {author} {\bibfnamefont {B.}~\bibnamefont {Schulte}},
  \bibinfo {author} {\bibfnamefont {F.-U.}\ \bibnamefont {Stein}}, \bibinfo
  {author} {\bibfnamefont {T.}~\bibnamefont {Matsuyama}}, \bibinfo {author}
  {\bibfnamefont {G.}~\bibnamefont {Jotzu}}, \bibinfo {author} {\bibfnamefont
  {G.}~\bibnamefont {Meier}},\ and\ \bibinfo {author} {\bibfnamefont
  {A.}~\bibnamefont {Cavalleri}},\ }\bibfield  {title} {\bibinfo {title}
  {Light-induced anomalous {H}all effect in graphene},\ }\href
  {https://doi.org/10.1038/s41567-019-0698-y} {\bibfield  {journal} {\bibinfo
  {journal} {Nat. Phys.}\ }\textbf {\bibinfo {volume} {16}},\ \bibinfo {pages}
  {38} (\bibinfo {year} {2020})}\BibitemShut {NoStop}%
\bibitem [{\citenamefont {H{\"u}bener}\ \emph {et~al.}(2018)\citenamefont
  {H{\"u}bener}, \citenamefont {De~Giovannini},\ and\ \citenamefont
  {Rubio}}]{Hubener2018}%
  \BibitemOpen
  \bibfield  {author} {\bibinfo {author} {\bibfnamefont {H.}~\bibnamefont
  {H{\"u}bener}}, \bibinfo {author} {\bibfnamefont {U.}~\bibnamefont
  {De~Giovannini}},\ and\ \bibinfo {author} {\bibfnamefont {A.}~\bibnamefont
  {Rubio}},\ }\bibfield  {title} {\bibinfo {title} {Phonon driven {F}loquet
  matter},\ }\href {https://doi.org/10.1021/acs.nanolett.7b05391} {\bibfield
  {journal} {\bibinfo  {journal} {Nano Lett.}\ }\textbf {\bibinfo {volume}
  {18}},\ \bibinfo {pages} {1535} (\bibinfo {year} {2018})}\BibitemShut
  {NoStop}%
\bibitem [{\citenamefont {Yaniv}\ \emph {et~al.}(2026)\citenamefont {Yaniv},
  \citenamefont {Chaudhary}, \citenamefont {Paiva},\ and\ \citenamefont
  {Juraschek}}]{Yaniv2026}%
  \BibitemOpen
  \bibfield  {author} {\bibinfo {author} {\bibfnamefont {O.}~\bibnamefont
  {Yaniv}}, \bibinfo {author} {\bibfnamefont {S.}~\bibnamefont {Chaudhary}},
  \bibinfo {author} {\bibfnamefont {C.}~\bibnamefont {Paiva}},\ and\ \bibinfo
  {author} {\bibfnamefont {D.~M.}\ \bibnamefont {Juraschek}},\ }\href@noop {}
  {\bibinfo {title} {Chiral-phonon-induced anomalous {H}all effect in bilayer
  {MoSe$_2$}}} (\bibinfo {year} {2026}),\ \Eprint
  {https://arxiv.org/abs/2611.15761} {arXiv:2611.15761 [cond-mat.mes-hall]}
  \BibitemShut {NoStop}%
\bibitem [{\citenamefont {Yao}\ \emph {et~al.}(2026)\citenamefont {Yao},
  \citenamefont {Zhang}, \citenamefont {Oka},\ and\ \citenamefont
  {Yokoyama}}]{Yao2026}%
  \BibitemOpen
  \bibfield  {author} {\bibinfo {author} {\bibfnamefont {D.}~\bibnamefont
  {Yao}}, \bibinfo {author} {\bibfnamefont {T.}~\bibnamefont {Zhang}}, \bibinfo
  {author} {\bibfnamefont {T.}~\bibnamefont {Oka}},\ and\ \bibinfo {author}
  {\bibfnamefont {T.}~\bibnamefont {Yokoyama}},\ }\href@noop {} {\bibinfo
  {title} {Magnetism and topology from circularly polarized phonon {F}loquet
  engineering}} (\bibinfo {year} {2026}),\ \Eprint
  {https://arxiv.org/abs/2606.10854} {arXiv:2606.10854 [cond-mat.mes-hall]}
  \BibitemShut {NoStop}%
\bibitem [{\citenamefont {Yoshida}\ and\ \citenamefont
  {Yokoyama}(2026)}]{YoshidaYokoyama2025}%
  \BibitemOpen
  \bibfield  {author} {\bibinfo {author} {\bibfnamefont {H.}~\bibnamefont
  {Yoshida}}\ and\ \bibinfo {author} {\bibfnamefont {T.}~\bibnamefont
  {Yokoyama}},\ }\bibfield  {title} {\bibinfo {title} {Emergent-gravity {H}all
  effect from quantum geometry},\ }\href {https://doi.org/10.1103/7cjk-63m2}
  {\bibfield  {journal} {\bibinfo  {journal} {Phys. Rev. Lett.}\ }\textbf
  {\bibinfo {volume} {137}},\ \bibinfo {pages} {206302} (\bibinfo {year}
  {2026})}\BibitemShut {NoStop}%
\bibitem [{\citenamefont {Maranzana}\ \emph {et~al.}(2026)\citenamefont
  {Maranzana}, \citenamefont {Shinada}, \citenamefont {Xie}, \citenamefont
  {Artyukhin},\ and\ \citenamefont {Nagaosa}}]{Maranzana2026}%
  \BibitemOpen
  \bibfield  {author} {\bibinfo {author} {\bibfnamefont {L.}~\bibnamefont
  {Maranzana}}, \bibinfo {author} {\bibfnamefont {K.}~\bibnamefont {Shinada}},
  \bibinfo {author} {\bibfnamefont {Y.-M.}\ \bibnamefont {Xie}}, \bibinfo
  {author} {\bibfnamefont {S.}~\bibnamefont {Artyukhin}},\ and\ \bibinfo
  {author} {\bibfnamefont {N.}~\bibnamefont {Nagaosa}},\ }\href@noop {}
  {\bibinfo {title} {Phase-space quantum geometry beyond adiabatic electron
  dynamics}} (\bibinfo {year} {2026}),\ \Eprint
  {https://arxiv.org/abs/2603.21262} {arXiv:2603.21262 [cond-mat.mes-hall]}
  \BibitemShut {NoStop}%
\bibitem [{\citenamefont {Chang}\ and\ \citenamefont
  {Niu}(1995)}]{ChangNiu1995}%
  \BibitemOpen
  \bibfield  {author} {\bibinfo {author} {\bibfnamefont {M.-C.}\ \bibnamefont
  {Chang}}\ and\ \bibinfo {author} {\bibfnamefont {Q.}~\bibnamefont {Niu}},\
  }\bibfield  {title} {\bibinfo {title} {{B}erry phase, hyperorbits, and the
  {H}ofstadter spectrum},\ }\href {https://doi.org/10.1103/PhysRevLett.75.1348}
  {\bibfield  {journal} {\bibinfo  {journal} {Phys. Rev. Lett.}\ }\textbf
  {\bibinfo {volume} {75}},\ \bibinfo {pages} {1348} (\bibinfo {year}
  {1995})}\BibitemShut {NoStop}%
\bibitem [{\citenamefont {Chang}\ and\ \citenamefont
  {Niu}(1996)}]{ChangNiu1996}%
  \BibitemOpen
  \bibfield  {author} {\bibinfo {author} {\bibfnamefont {M.-C.}\ \bibnamefont
  {Chang}}\ and\ \bibinfo {author} {\bibfnamefont {Q.}~\bibnamefont {Niu}},\
  }\bibfield  {title} {\bibinfo {title} {{B}erry phase, hyperorbits, and the
  {H}ofstadter spectrum: Semiclassical dynamics in magnetic {B}loch bands},\
  }\href {https://doi.org/10.1103/PhysRevB.53.7010} {\bibfield  {journal}
  {\bibinfo  {journal} {Phys. Rev. B}\ }\textbf {\bibinfo {volume} {53}},\
  \bibinfo {pages} {7010} (\bibinfo {year} {1996})}\BibitemShut {NoStop}%
\bibitem [{\citenamefont {Sundaram}\ and\ \citenamefont
  {Niu}(1999)}]{SundaramNiu1999}%
  \BibitemOpen
  \bibfield  {author} {\bibinfo {author} {\bibfnamefont {G.}~\bibnamefont
  {Sundaram}}\ and\ \bibinfo {author} {\bibfnamefont {Q.}~\bibnamefont {Niu}},\
  }\bibfield  {title} {\bibinfo {title} {Wave-packet dynamics in slowly
  perturbed crystals: Gradient corrections and {B}erry-phase effects},\ }\href
  {https://doi.org/10.1103/PhysRevB.59.14915} {\bibfield  {journal} {\bibinfo
  {journal} {Phys. Rev. B}\ }\textbf {\bibinfo {volume} {59}},\ \bibinfo
  {pages} {14915} (\bibinfo {year} {1999})}\BibitemShut {NoStop}%
\bibitem [{\citenamefont {Zhang}\ and\ \citenamefont
  {Niu}(2015)}]{ZhangNiu2015}%
  \BibitemOpen
  \bibfield  {author} {\bibinfo {author} {\bibfnamefont {L.}~\bibnamefont
  {Zhang}}\ and\ \bibinfo {author} {\bibfnamefont {Q.}~\bibnamefont {Niu}},\
  }\bibfield  {title} {\bibinfo {title} {Chiral phonons at high-symmetry points
  in monolayer hexagonal lattices},\ }\href
  {https://doi.org/10.1103/PhysRevLett.115.115502} {\bibfield  {journal}
  {\bibinfo  {journal} {Phys. Rev. Lett.}\ }\textbf {\bibinfo {volume} {115}},\
  \bibinfo {pages} {115502} (\bibinfo {year} {2015})}\BibitemShut {NoStop}%
\bibitem [{\citenamefont {Zhu}\ \emph {et~al.}(2018)\citenamefont {Zhu},
  \citenamefont {Yi}, \citenamefont {Li}, \citenamefont {Xiao}, \citenamefont
  {Zhang}, \citenamefont {Yang}, \citenamefont {Kaindl}, \citenamefont {Li},
  \citenamefont {Wang},\ and\ \citenamefont {Zhang}}]{ZhuEtAl2018}%
  \BibitemOpen
  \bibfield  {author} {\bibinfo {author} {\bibfnamefont {H.}~\bibnamefont
  {Zhu}}, \bibinfo {author} {\bibfnamefont {J.}~\bibnamefont {Yi}}, \bibinfo
  {author} {\bibfnamefont {M.-Y.}\ \bibnamefont {Li}}, \bibinfo {author}
  {\bibfnamefont {J.}~\bibnamefont {Xiao}}, \bibinfo {author} {\bibfnamefont
  {L.}~\bibnamefont {Zhang}}, \bibinfo {author} {\bibfnamefont {C.-W.}\
  \bibnamefont {Yang}}, \bibinfo {author} {\bibfnamefont {R.~A.}\ \bibnamefont
  {Kaindl}}, \bibinfo {author} {\bibfnamefont {L.-J.}\ \bibnamefont {Li}},
  \bibinfo {author} {\bibfnamefont {Y.}~\bibnamefont {Wang}},\ and\ \bibinfo
  {author} {\bibfnamefont {X.}~\bibnamefont {Zhang}},\ }\bibfield  {title}
  {\bibinfo {title} {Observation of chiral phonons},\ }\href
  {https://doi.org/10.1126/science.aar2711} {\bibfield  {journal} {\bibinfo
  {journal} {Science}\ }\textbf {\bibinfo {volume} {359}},\ \bibinfo {pages}
  {579} (\bibinfo {year} {2018})}\BibitemShut {NoStop}%
\bibitem [{\citenamefont {Juraschek}\ and\ \citenamefont
  {Spaldin}(2019)}]{JuraschekSpaldin2019}%
  \BibitemOpen
  \bibfield  {author} {\bibinfo {author} {\bibfnamefont {D.~M.}\ \bibnamefont
  {Juraschek}}\ and\ \bibinfo {author} {\bibfnamefont {N.~A.}\ \bibnamefont
  {Spaldin}},\ }\bibfield  {title} {\bibinfo {title} {Orbital magnetic moments
  of phonons},\ }\href {https://doi.org/10.1103/PhysRevMaterials.3.064405}
  {\bibfield  {journal} {\bibinfo  {journal} {Phys. Rev. Mater.}\ }\textbf
  {\bibinfo {volume} {3}},\ \bibinfo {pages} {064405} (\bibinfo {year}
  {2019})}\BibitemShut {NoStop}%
\bibitem [{\citenamefont {Juraschek}\ \emph {et~al.}(2025)\citenamefont
  {Juraschek}, \citenamefont {Geilhufe}, \citenamefont {Zhu}, \citenamefont
  {Basini}, \citenamefont {Baum}, \citenamefont {Baydin}, \citenamefont
  {Chaudhary}, \citenamefont {Fechner}, \citenamefont {Flebus}, \citenamefont
  {Grissonnanche}, \citenamefont {Kirilyuk}, \citenamefont {Lemeshko},
  \citenamefont {Maehrlein}, \citenamefont {Mignolet}, \citenamefont
  {Murakami}, \citenamefont {Niu}, \citenamefont {Nowak}, \citenamefont
  {Romao}, \citenamefont {Rostami}, \citenamefont {Satoh}, \citenamefont
  {Spaldin}, \citenamefont {Ueda},\ and\ \citenamefont
  {Zhang}}]{JuraschekEtAl2025}%
  \BibitemOpen
  \bibfield  {author} {\bibinfo {author} {\bibfnamefont {D.~M.}\ \bibnamefont
  {Juraschek}}, \bibinfo {author} {\bibfnamefont {R.~M.}\ \bibnamefont
  {Geilhufe}}, \bibinfo {author} {\bibfnamefont {H.}~\bibnamefont {Zhu}},
  \bibinfo {author} {\bibfnamefont {M.}~\bibnamefont {Basini}}, \bibinfo
  {author} {\bibfnamefont {P.}~\bibnamefont {Baum}}, \bibinfo {author}
  {\bibfnamefont {A.}~\bibnamefont {Baydin}}, \bibinfo {author} {\bibfnamefont
  {S.}~\bibnamefont {Chaudhary}}, \bibinfo {author} {\bibfnamefont
  {M.}~\bibnamefont {Fechner}}, \bibinfo {author} {\bibfnamefont
  {B.}~\bibnamefont {Flebus}}, \bibinfo {author} {\bibfnamefont
  {G.}~\bibnamefont {Grissonnanche}}, \bibinfo {author} {\bibfnamefont {A.~I.}\
  \bibnamefont {Kirilyuk}}, \bibinfo {author} {\bibfnamefont {M.}~\bibnamefont
  {Lemeshko}}, \bibinfo {author} {\bibfnamefont {S.~F.}\ \bibnamefont
  {Maehrlein}}, \bibinfo {author} {\bibfnamefont {M.}~\bibnamefont {Mignolet}},
  \bibinfo {author} {\bibfnamefont {S.}~\bibnamefont {Murakami}}, \bibinfo
  {author} {\bibfnamefont {Q.}~\bibnamefont {Niu}}, \bibinfo {author}
  {\bibfnamefont {U.}~\bibnamefont {Nowak}}, \bibinfo {author} {\bibfnamefont
  {C.~P.}\ \bibnamefont {Romao}}, \bibinfo {author} {\bibfnamefont
  {H.}~\bibnamefont {Rostami}}, \bibinfo {author} {\bibfnamefont
  {T.}~\bibnamefont {Satoh}}, \bibinfo {author} {\bibfnamefont {N.~A.}\
  \bibnamefont {Spaldin}}, \bibinfo {author} {\bibfnamefont {H.}~\bibnamefont
  {Ueda}},\ and\ \bibinfo {author} {\bibfnamefont {L.}~\bibnamefont {Zhang}},\
  }\bibfield  {title} {\bibinfo {title} {Chiral phonons},\ }\href
  {https://doi.org/10.1038/s41567-025-03001-9} {\bibfield  {journal} {\bibinfo
  {journal} {Nat. Phys.}\ }\textbf {\bibinfo {volume} {21}},\ \bibinfo {pages}
  {1532} (\bibinfo {year} {2025})}\BibitemShut {NoStop}%
\bibitem [{\citenamefont {Sun}\ \emph {et~al.}(2026)\citenamefont {Sun},
  \citenamefont {Wang}, \citenamefont {Chen}, \citenamefont {Wang},
  \citenamefont {Li}, \citenamefont {Chen},\ and\ \citenamefont
  {Zhang}}]{SunEtAl2026}%
  \BibitemOpen
  \bibfield  {author} {\bibinfo {author} {\bibfnamefont {H.}~\bibnamefont
  {Sun}}, \bibinfo {author} {\bibfnamefont {T.}~\bibnamefont {Wang}}, \bibinfo
  {author} {\bibfnamefont {Z.}~\bibnamefont {Chen}}, \bibinfo {author}
  {\bibfnamefont {Y.}~\bibnamefont {Wang}}, \bibinfo {author} {\bibfnamefont
  {X.}~\bibnamefont {Li}}, \bibinfo {author} {\bibfnamefont {H.}~\bibnamefont
  {Chen}},\ and\ \bibinfo {author} {\bibfnamefont {L.}~\bibnamefont {Zhang}},\
  }\bibfield  {title} {\bibinfo {title} {The rise of chiral phononics: From
  fundamental concepts to emergent quasiparticle interactions},\ }\href
  {https://doi.org/10.1016/j.physrep.2026.07.002} {\bibfield  {journal}
  {\bibinfo  {journal} {Phys. Rep.}\ }\textbf {\bibinfo {volume} {1195}},\
  \bibinfo {pages} {1} (\bibinfo {year} {2026})}\BibitemShut {NoStop}%
\bibitem [{\citenamefont {Ren}(2026)}]{Ren2026}%
  \BibitemOpen
  \bibfield  {author} {\bibinfo {author} {\bibfnamefont {Y.}~\bibnamefont
  {Ren}},\ }\bibfield  {title} {\bibinfo {title} {Nonadiabatic origin of
  quantum-metric effects via momentum-space metric tensor},\ }\href
  {https://doi.org/10.1103/k7yb-5c9t} {\bibfield  {journal} {\bibinfo
  {journal} {Phys. Rev. B}\ }\textbf {\bibinfo {volume} {113}},\ \bibinfo
  {pages} {134309} (\bibinfo {year} {2026})}\BibitemShut {NoStop}%
\bibitem [{\citenamefont {Ren}\ and\ \citenamefont
  {Sanchez~Barrero}(2026)}]{RenBarrero2026}%
  \BibitemOpen
  \bibfield  {author} {\bibinfo {author} {\bibfnamefont {Y.}~\bibnamefont
  {Ren}}\ and\ \bibinfo {author} {\bibfnamefont {M.~E.}\ \bibnamefont
  {Sanchez~Barrero}},\ }\bibfield  {title} {\bibinfo {title} {Nonadiabatic
  wave-packet dynamics: Nonadiabatic metric, quantum geometry, and
  gravitational analogy},\ }\href {https://doi.org/10.1103/pwvz-868b}
  {\bibfield  {journal} {\bibinfo  {journal} {Phys. Rev. B}\ }\textbf {\bibinfo
  {volume} {113}},\ \bibinfo {pages} {235107} (\bibinfo {year}
  {2026})}\BibitemShut {NoStop}%
\bibitem [{\citenamefont {Berry}(1984)}]{Berry1984}%
  \BibitemOpen
  \bibfield  {author} {\bibinfo {author} {\bibfnamefont {M.~V.}\ \bibnamefont
  {Berry}},\ }\bibfield  {title} {\bibinfo {title} {Quantal phase factors
  accompanying adiabatic changes},\ }\href
  {https://doi.org/10.1098/rspa.1984.0023} {\bibfield  {journal} {\bibinfo
  {journal} {Proc. R. Soc. A}\ }\textbf {\bibinfo {volume} {392}},\ \bibinfo
  {pages} {45} (\bibinfo {year} {1984})}\BibitemShut {NoStop}%
\bibitem [{\citenamefont {Mameda}\ and\ \citenamefont
  {Yamamoto}(2025)}]{MamedaYamamoto}%
  \BibitemOpen
  \bibfield  {author} {\bibinfo {author} {\bibfnamefont {K.}~\bibnamefont
  {Mameda}}\ and\ \bibinfo {author} {\bibfnamefont {N.}~\bibnamefont
  {Yamamoto}},\ }\href@noop {} {\bibinfo {title} {Quantum metric corrections to
  {L}iouville's theorem and chiral kinetic theory}} (\bibinfo {year} {2025}),\
  \Eprint {https://arxiv.org/abs/2509.15731} {arXiv:2509.15731 [hep-th]}
  \BibitemShut {NoStop}%
\bibitem [{\citenamefont {Thouless}(1983)}]{Thouless1983}%
  \BibitemOpen
  \bibfield  {author} {\bibinfo {author} {\bibfnamefont {D.~J.}\ \bibnamefont
  {Thouless}},\ }\bibfield  {title} {\bibinfo {title} {Quantization of particle
  transport},\ }\href {https://doi.org/10.1103/PhysRevB.27.6083} {\bibfield
  {journal} {\bibinfo  {journal} {Phys. Rev. B}\ }\textbf {\bibinfo {volume}
  {27}},\ \bibinfo {pages} {6083} (\bibinfo {year} {1983})}\BibitemShut
  {NoStop}%
\bibitem [{\citenamefont {Xiao}\ \emph {et~al.}(2009)\citenamefont {Xiao},
  \citenamefont {Shi}, \citenamefont {Clougherty},\ and\ \citenamefont
  {Niu}}]{Xiao2009}%
  \BibitemOpen
  \bibfield  {author} {\bibinfo {author} {\bibfnamefont {D.}~\bibnamefont
  {Xiao}}, \bibinfo {author} {\bibfnamefont {J.}~\bibnamefont {Shi}}, \bibinfo
  {author} {\bibfnamefont {D.~P.}\ \bibnamefont {Clougherty}},\ and\ \bibinfo
  {author} {\bibfnamefont {Q.}~\bibnamefont {Niu}},\ }\bibfield  {title}
  {\bibinfo {title} {Polarization and adiabatic pumping in inhomogeneous
  crystals},\ }\href {https://doi.org/10.1103/PhysRevLett.102.087602}
  {\bibfield  {journal} {\bibinfo  {journal} {Phys. Rev. Lett.}\ }\textbf
  {\bibinfo {volume} {102}},\ \bibinfo {pages} {087602} (\bibinfo {year}
  {2009})}\BibitemShut {NoStop}%
\bibitem [{SMa()}]{SMarXiv}%
  \BibitemOpen
  \href@noop {} {}\bibinfo {note} {See the Supplemental Material appended to
  this manuscript for the derivation of the Hall conductivity and the details
  of the axial-phonon and spin models.}\BibitemShut {Stop}%
\bibitem [{\citenamefont {Kohler}\ \emph {et~al.}(2005)\citenamefont {Kohler},
  \citenamefont {Lehmann},\ and\ \citenamefont
  {H\"{a}nggi}}]{kohlerDrivenQuantumTransport2005}%
  \BibitemOpen
  \bibfield  {author} {\bibinfo {author} {\bibfnamefont {S.}~\bibnamefont
  {Kohler}}, \bibinfo {author} {\bibfnamefont {J.}~\bibnamefont {Lehmann}},\
  and\ \bibinfo {author} {\bibfnamefont {P.}~\bibnamefont {H\"{a}nggi}},\
  }\bibfield  {title} {\bibinfo {title} {Driven quantum transport on the
  nanoscale},\ }\href {https://doi.org/10.1016/j.physrep.2004.11.002}
  {\bibfield  {journal} {\bibinfo  {journal} {Phys. Rep.}\ }\textbf {\bibinfo
  {volume} {406}},\ \bibinfo {pages} {379} (\bibinfo {year}
  {2005})}\BibitemShut {NoStop}%
\bibitem [{\citenamefont {Sasaki}\ and\ \citenamefont
  {Saito}(2008)}]{SasakiSaito2008}%
  \BibitemOpen
  \bibfield  {author} {\bibinfo {author} {\bibfnamefont {K.-i.}\ \bibnamefont
  {Sasaki}}\ and\ \bibinfo {author} {\bibfnamefont {R.}~\bibnamefont {Saito}},\
  }\bibfield  {title} {\bibinfo {title} {Pseudospin and deformation-induced
  gauge field in graphene},\ }\href {https://doi.org/10.1143/PTPS.176.253}
  {\bibfield  {journal} {\bibinfo  {journal} {Prog. Theor. Phys. Suppl.}\
  }\textbf {\bibinfo {volume} {176}},\ \bibinfo {pages} {253} (\bibinfo {year}
  {2008})}\BibitemShut {NoStop}%
\bibitem [{\citenamefont {Hamada}\ and\ \citenamefont
  {Murakami}(2020)}]{HamadaMurakami2020}%
  \BibitemOpen
  \bibfield  {author} {\bibinfo {author} {\bibfnamefont {M.}~\bibnamefont
  {Hamada}}\ and\ \bibinfo {author} {\bibfnamefont {S.}~\bibnamefont
  {Murakami}},\ }\bibfield  {title} {\bibinfo {title} {Conversion between
  electron spin and microscopic atomic rotation},\ }\href
  {https://doi.org/10.1103/PhysRevResearch.2.023275} {\bibfield  {journal}
  {\bibinfo  {journal} {Phys. Rev. Research}\ }\textbf {\bibinfo {volume}
  {2}},\ \bibinfo {pages} {023275} (\bibinfo {year} {2020})}\BibitemShut
  {NoStop}%
\bibitem [{\citenamefont {Chen}\ \emph {et~al.}(2021)\citenamefont {Chen},
  \citenamefont {Chen}, \citenamefont {Deng}, \citenamefont {Watanabe},
  \citenamefont {Taniguchi}, \citenamefont {Huang},\ and\ \citenamefont
  {Xia}}]{ChenEtAl2021}%
  \BibitemOpen
  \bibfield  {author} {\bibinfo {author} {\bibfnamefont {C.}~\bibnamefont
  {Chen}}, \bibinfo {author} {\bibfnamefont {X.}~\bibnamefont {Chen}}, \bibinfo
  {author} {\bibfnamefont {B.}~\bibnamefont {Deng}}, \bibinfo {author}
  {\bibfnamefont {K.}~\bibnamefont {Watanabe}}, \bibinfo {author}
  {\bibfnamefont {T.}~\bibnamefont {Taniguchi}}, \bibinfo {author}
  {\bibfnamefont {S.}~\bibnamefont {Huang}},\ and\ \bibinfo {author}
  {\bibfnamefont {F.}~\bibnamefont {Xia}},\ }\bibfield  {title} {\bibinfo
  {title} {Probing interlayer interaction via chiral phonons in layered
  honeycomb materials},\ }\href {https://doi.org/10.1103/PhysRevB.103.035405}
  {\bibfield  {journal} {\bibinfo  {journal} {Phys. Rev. B}\ }\textbf {\bibinfo
  {volume} {103}},\ \bibinfo {pages} {035405} (\bibinfo {year}
  {2021})}\BibitemShut {NoStop}%
\bibitem [{\citenamefont {Sonntag}\ \emph {et~al.}(2021)\citenamefont
  {Sonntag}, \citenamefont {Reichardt}, \citenamefont {Beschoten},\ and\
  \citenamefont {Stampfer}}]{SonntagEtAl2021}%
  \BibitemOpen
  \bibfield  {author} {\bibinfo {author} {\bibfnamefont {J.}~\bibnamefont
  {Sonntag}}, \bibinfo {author} {\bibfnamefont {S.}~\bibnamefont {Reichardt}},
  \bibinfo {author} {\bibfnamefont {B.}~\bibnamefont {Beschoten}},\ and\
  \bibinfo {author} {\bibfnamefont {C.}~\bibnamefont {Stampfer}},\ }\bibfield
  {title} {\bibinfo {title} {Electrical control over phonon polarization in
  strained graphene},\ }\href {https://doi.org/10.1021/acs.nanolett.0c05043}
  {\bibfield  {journal} {\bibinfo  {journal} {Nano Lett.}\ }\textbf {\bibinfo
  {volume} {21}},\ \bibinfo {pages} {2898} (\bibinfo {year}
  {2021})}\BibitemShut {NoStop}%
\bibitem [{\citenamefont {Zhang}\ \emph {et~al.}(2026)\citenamefont {Zhang},
  \citenamefont {Wang}, \citenamefont {Wang}, \citenamefont {Lin},
  \citenamefont {Wang}, \citenamefont {Zhong}, \citenamefont {Liu},
  \citenamefont {Wu}, \citenamefont {Chen}, \citenamefont {Shi}, \citenamefont
  {Lou}, \citenamefont {Li}, \citenamefont {Xie}, \citenamefont {Mei},
  \citenamefont {Zhu}, \citenamefont {Zhang}, \citenamefont {Wu},\ and\
  \citenamefont {Tan}}]{ZhangEtAl2026}%
  \BibitemOpen
  \bibfield  {author} {\bibinfo {author} {\bibfnamefont {Y.-F.}\ \bibnamefont
  {Zhang}}, \bibinfo {author} {\bibfnamefont {T.-T.}\ \bibnamefont {Wang}},
  \bibinfo {author} {\bibfnamefont {Z.-J.}\ \bibnamefont {Wang}}, \bibinfo
  {author} {\bibfnamefont {M.-L.}\ \bibnamefont {Lin}}, \bibinfo {author}
  {\bibfnamefont {Y.}~\bibnamefont {Wang}}, \bibinfo {author} {\bibfnamefont
  {Z.-J.}\ \bibnamefont {Zhong}}, \bibinfo {author} {\bibfnamefont {X.-L.}\
  \bibnamefont {Liu}}, \bibinfo {author} {\bibfnamefont {H.}~\bibnamefont
  {Wu}}, \bibinfo {author} {\bibfnamefont {L.-S.}\ \bibnamefont {Chen}},
  \bibinfo {author} {\bibfnamefont {Y.-M.}\ \bibnamefont {Shi}}, \bibinfo
  {author} {\bibfnamefont {J.-Y.}\ \bibnamefont {Lou}}, \bibinfo {author}
  {\bibfnamefont {L.-H.}\ \bibnamefont {Li}}, \bibinfo {author} {\bibfnamefont
  {J.-L.}\ \bibnamefont {Xie}}, \bibinfo {author} {\bibfnamefont
  {R.}~\bibnamefont {Mei}}, \bibinfo {author} {\bibfnamefont {T.-Y.}\
  \bibnamefont {Zhu}}, \bibinfo {author} {\bibfnamefont {L.-F.}\ \bibnamefont
  {Zhang}}, \bibinfo {author} {\bibfnamefont {J.-B.}\ \bibnamefont {Wu}},\ and\
  \bibinfo {author} {\bibfnamefont {P.-H.}\ \bibnamefont {Tan}},\ }\href@noop
  {} {\bibinfo {title} {Reconfigurable chiral phonons and their selection in
  asymmetrically stacked graphene moir{\'e} superlattices}} (\bibinfo {year}
  {2026}),\ \Eprint {https://arxiv.org/abs/2611.32466} {arXiv:2611.32466
  [cond-mat.mes-hall]} \BibitemShut {NoStop}%
\bibitem [{\citenamefont {Pereira}\ \emph {et~al.}(2009)\citenamefont
  {Pereira}, \citenamefont {Castro~Neto},\ and\ \citenamefont
  {Peres}}]{Pereira2009}%
  \BibitemOpen
  \bibfield  {author} {\bibinfo {author} {\bibfnamefont {V.~M.}\ \bibnamefont
  {Pereira}}, \bibinfo {author} {\bibfnamefont {A.~H.}\ \bibnamefont
  {Castro~Neto}},\ and\ \bibinfo {author} {\bibfnamefont {N.~M.~R.}\
  \bibnamefont {Peres}},\ }\bibfield  {title} {\bibinfo {title} {Tight-binding
  approach to uniaxial strain in graphene},\ }\href
  {https://doi.org/10.1103/PhysRevB.80.045401} {\bibfield  {journal} {\bibinfo
  {journal} {Phys. Rev. B}\ }\textbf {\bibinfo {volume} {80}},\ \bibinfo
  {pages} {045401} (\bibinfo {year} {2009})}\BibitemShut {NoStop}%
\bibitem [{\citenamefont {Hasan}\ and\ \citenamefont
  {Kane}(2010)}]{HasanKane2010}%
  \BibitemOpen
  \bibfield  {author} {\bibinfo {author} {\bibfnamefont {M.~Z.}\ \bibnamefont
  {Hasan}}\ and\ \bibinfo {author} {\bibfnamefont {C.~L.}\ \bibnamefont
  {Kane}},\ }\bibfield  {title} {\bibinfo {title} {Colloquium: Topological
  insulators},\ }\href {https://doi.org/10.1103/RevModPhys.82.3045} {\bibfield
  {journal} {\bibinfo  {journal} {Rev. Mod. Phys.}\ }\textbf {\bibinfo {volume}
  {82}},\ \bibinfo {pages} {3045} (\bibinfo {year} {2010})}\BibitemShut
  {NoStop}%
\bibitem [{\citenamefont {Garate}\ and\ \citenamefont
  {Franz}(2010)}]{GarateFranz2010}%
  \BibitemOpen
  \bibfield  {author} {\bibinfo {author} {\bibfnamefont {I.}~\bibnamefont
  {Garate}}\ and\ \bibinfo {author} {\bibfnamefont {M.}~\bibnamefont {Franz}},\
  }\bibfield  {title} {\bibinfo {title} {Inverse spin-galvanic effect in the
  interface between a topological insulator and a ferromagnet},\ }\href
  {https://doi.org/10.1103/PhysRevLett.104.146802} {\bibfield  {journal}
  {\bibinfo  {journal} {Phys. Rev. Lett.}\ }\textbf {\bibinfo {volume} {104}},\
  \bibinfo {pages} {146802} (\bibinfo {year} {2010})}\BibitemShut {NoStop}%
\bibitem [{\citenamefont {Yokoyama}\ \emph {et~al.}(2010)\citenamefont
  {Yokoyama}, \citenamefont {Zang},\ and\ \citenamefont
  {Nagaosa}}]{YokoyamaZangNagaosa2010}%
  \BibitemOpen
  \bibfield  {author} {\bibinfo {author} {\bibfnamefont {T.}~\bibnamefont
  {Yokoyama}}, \bibinfo {author} {\bibfnamefont {J.}~\bibnamefont {Zang}},\
  and\ \bibinfo {author} {\bibfnamefont {N.}~\bibnamefont {Nagaosa}},\
  }\bibfield  {title} {\bibinfo {title} {Theoretical study of the dynamics of
  magnetization on the topological surface},\ }\href
  {https://doi.org/10.1103/PhysRevB.81.241410} {\bibfield  {journal} {\bibinfo
  {journal} {Phys. Rev. B}\ }\textbf {\bibinfo {volume} {81}},\ \bibinfo
  {pages} {241410(R)} (\bibinfo {year} {2010})}\BibitemShut {NoStop}%
\bibitem [{\citenamefont {Tserkovnyak}\ and\ \citenamefont
  {Loss}(2012)}]{TserkovnyakLoss2012}%
  \BibitemOpen
  \bibfield  {author} {\bibinfo {author} {\bibfnamefont {Y.}~\bibnamefont
  {Tserkovnyak}}\ and\ \bibinfo {author} {\bibfnamefont {D.}~\bibnamefont
  {Loss}},\ }\bibfield  {title} {\bibinfo {title} {Thin-film magnetization
  dynamics on the surface of a topological insulator},\ }\href
  {https://doi.org/10.1103/PhysRevLett.108.187201} {\bibfield  {journal}
  {\bibinfo  {journal} {Phys. Rev. Lett.}\ }\textbf {\bibinfo {volume} {108}},\
  \bibinfo {pages} {187201} (\bibinfo {year} {2012})}\BibitemShut {NoStop}%
\bibitem [{\citenamefont {Nogueira}\ and\ \citenamefont
  {Eremin}(2012)}]{NogueiraEremin2012}%
  \BibitemOpen
  \bibfield  {author} {\bibinfo {author} {\bibfnamefont {F.~S.}\ \bibnamefont
  {Nogueira}}\ and\ \bibinfo {author} {\bibfnamefont {I.}~\bibnamefont
  {Eremin}},\ }\bibfield  {title} {\bibinfo {title} {Fluctuation-induced
  magnetization dynamics and criticality at the interface of a topological
  insulator with a magnetically ordered layer},\ }\href
  {https://doi.org/10.1103/PhysRevLett.109.237203} {\bibfield  {journal}
  {\bibinfo  {journal} {Phys. Rev. Lett.}\ }\textbf {\bibinfo {volume} {109}},\
  \bibinfo {pages} {237203} (\bibinfo {year} {2012})}\BibitemShut {NoStop}%
\bibitem [{\citenamefont {Ueda}\ \emph {et~al.}(2012)\citenamefont {Ueda},
  \citenamefont {Takeuchi}, \citenamefont {Tatara},\ and\ \citenamefont
  {Yokoyama}}]{Ueda2012}%
  \BibitemOpen
  \bibfield  {author} {\bibinfo {author} {\bibfnamefont {H.~T.}\ \bibnamefont
  {Ueda}}, \bibinfo {author} {\bibfnamefont {A.}~\bibnamefont {Takeuchi}},
  \bibinfo {author} {\bibfnamefont {G.}~\bibnamefont {Tatara}},\ and\ \bibinfo
  {author} {\bibfnamefont {T.}~\bibnamefont {Yokoyama}},\ }\bibfield  {title}
  {\bibinfo {title} {Topological charge pumping effect by the magnetization
  dynamics on the surface of three-dimensional topological insulators},\ }\href
  {https://doi.org/10.1103/PhysRevB.85.115110} {\bibfield  {journal} {\bibinfo
  {journal} {Phys. Rev. B}\ }\textbf {\bibinfo {volume} {85}},\ \bibinfo
  {pages} {115110} (\bibinfo {year} {2012})}\BibitemShut {NoStop}%
\bibitem [{\citenamefont {Grutter}\ and\ \citenamefont
  {He}(2021)}]{GrutterHe2021}%
  \BibitemOpen
  \bibfield  {author} {\bibinfo {author} {\bibfnamefont {A.~J.}\ \bibnamefont
  {Grutter}}\ and\ \bibinfo {author} {\bibfnamefont {Q.~L.}\ \bibnamefont
  {He}},\ }\bibfield  {title} {\bibinfo {title} {Magnetic proximity effects in
  topological insulator heterostructures: Implementation and
  characterization},\ }\href
  {https://doi.org/10.1103/PhysRevMaterials.5.090301} {\bibfield  {journal}
  {\bibinfo  {journal} {Phys. Rev. Mater.}\ }\textbf {\bibinfo {volume} {5}},\
  \bibinfo {pages} {090301} (\bibinfo {year} {2021})}\BibitemShut {NoStop}%
\bibitem [{\citenamefont {Bhattacharyya}\ \emph {et~al.}(2021)\citenamefont
  {Bhattacharyya}, \citenamefont {Akhgar}, \citenamefont {Gebert},
  \citenamefont {Karel}, \citenamefont {Edmonds},\ and\ \citenamefont
  {Fuhrer}}]{BhattacharyyaEtAl2021}%
  \BibitemOpen
  \bibfield  {author} {\bibinfo {author} {\bibfnamefont {S.}~\bibnamefont
  {Bhattacharyya}}, \bibinfo {author} {\bibfnamefont {G.}~\bibnamefont
  {Akhgar}}, \bibinfo {author} {\bibfnamefont {M.}~\bibnamefont {Gebert}},
  \bibinfo {author} {\bibfnamefont {J.}~\bibnamefont {Karel}}, \bibinfo
  {author} {\bibfnamefont {M.~T.}\ \bibnamefont {Edmonds}},\ and\ \bibinfo
  {author} {\bibfnamefont {M.~S.}\ \bibnamefont {Fuhrer}},\ }\bibfield  {title}
  {\bibinfo {title} {Recent progress in proximity coupling of magnetism to
  topological insulators},\ }\href {https://doi.org/10.1002/adma.202007795}
  {\bibfield  {journal} {\bibinfo  {journal} {Adv. Mater.}\ }\textbf {\bibinfo
  {volume} {33}},\ \bibinfo {pages} {2007795} (\bibinfo {year}
  {2021})}\BibitemShut {NoStop}%
\bibitem [{\citenamefont {Liu}\ and\ \citenamefont
  {Hesjedal}(2023)}]{LiuHesjedal2023}%
  \BibitemOpen
  \bibfield  {author} {\bibinfo {author} {\bibfnamefont {J.}~\bibnamefont
  {Liu}}\ and\ \bibinfo {author} {\bibfnamefont {T.}~\bibnamefont {Hesjedal}},\
  }\bibfield  {title} {\bibinfo {title} {Magnetic topological insulator
  heterostructures: A review},\ }\href {https://doi.org/10.1002/adma.202102427}
  {\bibfield  {journal} {\bibinfo  {journal} {Adv. Mater.}\ }\textbf {\bibinfo
  {volume} {35}},\ \bibinfo {pages} {2102427} (\bibinfo {year}
  {2023})}\BibitemShut {NoStop}%
\bibitem [{\citenamefont {Yao}\ \emph {et~al.}(2021)\citenamefont {Yao},
  \citenamefont {Ji}, \citenamefont {Chen}, \citenamefont {He},\ and\
  \citenamefont {Kou}}]{YaoEtAl2021}%
  \BibitemOpen
  \bibfield  {author} {\bibinfo {author} {\bibfnamefont {Q.}~\bibnamefont
  {Yao}}, \bibinfo {author} {\bibfnamefont {Y.}~\bibnamefont {Ji}}, \bibinfo
  {author} {\bibfnamefont {P.}~\bibnamefont {Chen}}, \bibinfo {author}
  {\bibfnamefont {Q.-L.}\ \bibnamefont {He}},\ and\ \bibinfo {author}
  {\bibfnamefont {X.}~\bibnamefont {Kou}},\ }\bibfield  {title} {\bibinfo
  {title} {Topological insulators-based magnetic heterostructures},\ }\href
  {https://doi.org/10.1080/23746149.2020.1870560} {\bibfield  {journal}
  {\bibinfo  {journal} {Adv. Phys. X}\ }\textbf {\bibinfo {volume} {6}},\
  \bibinfo {pages} {1870560} (\bibinfo {year} {2021})}\BibitemShut {NoStop}%
\bibitem [{\citenamefont {Qi}\ \emph {et~al.}(2008)\citenamefont {Qi},
  \citenamefont {Hughes},\ and\ \citenamefont {Zhang}}]{QiHughesZhang2008}%
  \BibitemOpen
  \bibfield  {author} {\bibinfo {author} {\bibfnamefont {X.-L.}\ \bibnamefont
  {Qi}}, \bibinfo {author} {\bibfnamefont {T.~L.}\ \bibnamefont {Hughes}},\
  and\ \bibinfo {author} {\bibfnamefont {S.-C.}\ \bibnamefont {Zhang}},\
  }\bibfield  {title} {\bibinfo {title} {Topological field theory of
  time-reversal invariant insulators},\ }\href
  {https://doi.org/10.1103/PhysRevB.78.195424} {\bibfield  {journal} {\bibinfo
  {journal} {Phys. Rev. B}\ }\textbf {\bibinfo {volume} {78}},\ \bibinfo
  {pages} {195424} (\bibinfo {year} {2008})}\BibitemShut {NoStop}%
\bibitem [{\citenamefont {Lihm}\ and\ \citenamefont
  {Park}(2021)}]{LihmPark2021}%
  \BibitemOpen
  \bibfield  {author} {\bibinfo {author} {\bibfnamefont {J.-M.}\ \bibnamefont
  {Lihm}}\ and\ \bibinfo {author} {\bibfnamefont {C.-H.}\ \bibnamefont
  {Park}},\ }\bibfield  {title} {\bibinfo {title} {{W}annier function
  perturbation theory: Localized representation and interpolation of wave
  function perturbation},\ }\href {https://doi.org/10.1103/PhysRevX.11.041053}
  {\bibfield  {journal} {\bibinfo  {journal} {Phys. Rev. X}\ }\textbf {\bibinfo
  {volume} {11}},\ \bibinfo {pages} {041053} (\bibinfo {year}
  {2021})}\BibitemShut {NoStop}%
\end{thebibliography}%

%% ============================================================
%% Supplemental Material (arXiv version only)
%% ============================================================
\ifwithSM
  \clearpage
  \onecolumngrid
  \begin{center}
    {\large\textbf{Supplemental Material for ``\EGChTitle''}}\\[0.3cm]
    Hiroki Yoshida and Takehito Yokoyama
  \end{center}
  %% ============================================================
%% SM numbering: reset counters and prefix with "S"
%% \input right before EGCh_SM_body.tex (both arXiv-combined and standalone)
%% ============================================================
\setcounter{equation}{0}
\setcounter{figure}{0}
\setcounter{table}{0}
\setcounter{section}{0}
\setcounter{subsection}{0}
\setcounter{secnumdepth}{3}% revtex (prl) suppresses section numbers; restore them in the SM
\setcounter{footnote}{0}
\setcounter{page}{1}
\renewcommand{\theequation}{S\arabic{equation}}
\renewcommand{\thefigure}{S\arabic{figure}}
\renewcommand{\thetable}{S\Roman{table}}
\renewcommand{\thesection}{S-\Roman{section}}
\renewcommand{\thepage}{S\arabic{page}}
\makeatletter
\@ifpackageloaded{hyperref}{%
  % distinct hyperref anchors (avoid "destination with the same identifier")
  \renewcommand{\theHequation}{S\arabic{equation}}%
  \renewcommand{\theHfigure}{S\arabic{figure}}%
  \renewcommand{\theHtable}{S\arabic{table}}%
  \renewcommand{\theHsection}{S\arabic{section}}%
}{}
\makeatother

  %% ============================================================
%% Supplemental Material: body only (no preamble, no \begin{document})
%%   - arXiv version : \input at the end of EGCh_YY_main.tex  (\withSMtrue)
%%   - APS version   : \input by EGCh_YY_supp.tex (standalone PDF)
%%
%% Label convention: prefix every label in this file with "s:"
%%   (s:sec:..., s:eq:..., s:fig:...) so that it never clashes with
%%   labels of the main text.  Main-text labels (eq:lagrangian, ...)
%%   can be referenced directly with \ref / \eqref in both versions.
%% Citations: every reference cited here must also appear in the
%%   reference list of the main text (APS rule); see the comment at
%%   the first \citeSM in EGCh_YY_main.tex.
%% ============================================================

\section{Derivation of the Hall conductivity}
\label{s:sec:hall}
In this section, we derive the Hall conductivity in Eq.~\eqref{eq:general_Hall_conductivity} in the main text using the semiclassical wave-packet theory and the Boltzmann theory.
We use the notation of the main text: $\bm X=(\bp,\blambda)$, Greek indices run over both momentum and parameter coordinates, Latin indices $a,b,c$ run over momentum coordinates, and $i,j,k$ run over parameter coordinates.
The electron charge is $-e$ with $e>0$.

\subsection{Equations of motion in a uniform static electric field}
\label{s:sec:hall_eom}
We assume that the electric field $\bm E$ is uniform and static.
All the time dependence of the Bloch Hamiltonian comes from the periodic parameters,
\begin{equation}
  \blambda(t)=\bm\Lambda(\omega t),\qquad
  \dot\blambda=\mathcal O(\omega),
  \label{s:eq:slow_drive}
\end{equation}
while the temperature is fixed and the chemical potential $\mu(t)$ may vary slowly, $\dot\mu=\mathcal O(\omega)$.
The equation of motion $\dot p_a=-eE_a$ gives $\ddot p_a=0$, and the velocity of a wave packet in the $n$th band becomes~\cite{YoshidaYokoyama2025}
\begin{equation}
  \begin{aligned}
  \dot r_a^n={}&\frac{\partial\eps_n}{\partial p_a}
     +e\hbar\Omega^{n}_{ab}E_b
     +e^2\hbar^2\Gamma^{n}_{abc}E_bE_c
     -\hbar\Omega^{n}_{aj}\dot\lambda_j
     -2e\hbar^2\Gamma^{n}_{abj}E_b\dot\lambda_j\\
   &+\hbar^2\Gamma^{n}_{aij}\dot\lambda_i\dot\lambda_j
     +\hbar^2G^{n}_{aj}\ddot\lambda_j .
  \end{aligned}
  \label{s:eq:velocity_static}
\end{equation}
The wave-packet energy $\tilde\eps_n=\eps_n+\hbar^2G^{n}_{\mu\nu}\dot X_\mu\dot X_\nu/2$~\cite{YoshidaYokoyama2025} reads
\begin{equation}
  \tilde\eps_n=\eps_n+\frac{\hbar^2}{2}\left(
     e^2G^{n}_{ab}E_aE_b
     -2eG^{n}_{aj}E_a\dot\lambda_j
     +G^{n}_{ij}\dot\lambda_i\dot\lambda_j\right).
  \label{s:eq:energy}
\end{equation}

We keep terms up to $\mathcal O(\hbar^2)$, $\mathcal O(\tau)$, $\mathcal O(\omega)$, and $\mathcal O(E)$ in the current, and $\simeq$ denotes equality within this truncation.
Equations~\eqref{s:eq:velocity_static} and \eqref{s:eq:energy} then reduce to, respectively, 
\begin{align}
  \dot r_a^n&\simeq\frac{\partial\eps_n}{\partial p_a}
     +e\hbar\Omega^{n}_{ab}E_b
     -\hbar\Omega^{n}_{aj}\dot\lambda_j
     -2e\hbar^2\Gamma^{n}_{abj}E_b\dot\lambda_j,
  \label{s:eq:velocity_retained}\\
  \delta\eps_n\equiv\tilde\eps_n-\eps_n&\simeq-e\hbar^2G^{n}_{bj}E_b\dot\lambda_j .
  \label{s:eq:energy_retained}
\end{align}

\subsection{Distribution function}
\label{s:sec:hall_distribution}
In the relaxation-time approximation with a constant relaxation time $\tau$, the spatially uniform Boltzmann equation~\eqref{eq:Boltzmann} relaxes $f_n(\bp,t)$ toward $f_{\mathrm{FD}}(\tilde\eps_n,t)$, where
\begin{equation}
  f_{\mathrm{FD}}(\epsilon,t)=\frac{1}{e^{\beta[\epsilon-\mu(t)]}+1},\qquad \beta=\frac{1}{k_{\mathrm B}T}.
  \label{s:eq:fermi}
\end{equation}
Here $\tilde\eps_n$ is the corrected wave-packet energy.
Iterating Eq.~\eqref{eq:Boltzmann} once, we obtain
\begin{align}
  f_n&\simeq f_{\mathrm{FD}}(\tilde\eps_n,t)-\tau\left(\partial_t+\dot p_a\partial_{p_a}\right)f_{\mathrm{FD}}(\tilde\eps_n,t)\nonumber\\
  &=f_{\mathrm{FD}}(\tilde\eps_n,t)-\tau f'_{\mathrm{FD}}(\tilde\eps_n,t)
    \left[\left(\partial_t+\dot p_a\partial_{p_a}\right)\tilde\eps_n-\dot\mu\right],
  \label{s:eq:distribution_iteration}
\end{align}
where the prime denotes differentiation with respect to the energy argument.
Since the drift derivative $\tau(\partial_t+\dot p_a\partial_{p_a})\delta\eps_n$ contributes only beyond the retained orders, only the band energy is needed in the relaxation correction:
\begin{equation}
  \left(\partial_t+\dot p_a\partial_{p_a}\right)\eps_n-\dot\mu
  =-eE_b\frac{\partial\eps_n}{\partial p_b}
   +\frac{\partial\eps_n}{\partial\lambda_j}\dot\lambda_j
   -\dot\mu .
  \label{s:eq:band_energy_drift}
\end{equation}
We write $f_{0n}=f_{\mathrm{FD}}(\eps_n,t)$ and $f'_{0n}=\left.\partial_\epsilon f_{\mathrm{FD}}(\epsilon,t)\right|_{\epsilon=\eps_n}$. Time derivatives of $f_{0n}$ in the conductivity formulas are taken at fixed $\bp$.
Expanding $f_{\mathrm{FD}}(\tilde\eps_n,t)$ around $\eps_n$ with Eq.~\eqref{s:eq:energy_retained}, we find
\begin{equation}
  f_n\simeq f_{0n}
   -e\hbar^2f'_{0n}G^n_{bj}E_b\dot\lambda_j
   +\tau f'_{0n}\left(
     eE_b\frac{\partial\eps_n}{\partial p_b}
     -\frac{\partial\eps_n}{\partial\lambda_j}\dot\lambda_j
     +\dot\mu\right).
  \label{s:eq:distribution_retained}
\end{equation}
The second term comes from the energy correction~\eqref{s:eq:energy_retained} and reflects our assumption that scattering relaxes the wave packets toward instantaneous equilibrium with respect to their corrected energy $\tilde\eps_n$.
This term gives the contribution $-\partial_aG^n_{bj}$ in Eq.~\eqref{s:eq:conductivity} below and, after antisymmetrization, one third of the Christoffel term in Eq.~\eqref{s:eq:hall_final}.
If the distribution instead relaxes toward $f_{0n}=f_{\mathrm{FD}}(\eps_n,t)$ of the band energy, the factor $3/2$ in Eq.~\eqref{eq:Hall_Gamma} should be replaced by $1$, while all the qualitative conclusions (the Fermi-surface character, the sign reversal under the reversal of the handedness, and the symmetry constraints) remain unchanged.
A comparison with a fully quantum-mechanical calculation, e.g., adiabatic perturbation theory or the Floquet--Kubo formula, which may give additional interband corrections, is left for future work.

\subsection{Current and conductivity}
\label{s:sec:hall_current}
The phase-space measure correction is $D=1+e\hbar^2G^{n}_{ab}\partial_{r_a}E_b+\mathcal O(\hbar^3)$~\cite{MamedaYamamoto}, so that $D=1$ for a uniform electric field.
Substituting Eqs.~\eqref{s:eq:velocity_retained} and \eqref{s:eq:distribution_retained} into the current density $j_a=-e\pnint\dot r_a^n f_n$, we obtain
\begin{equation}
  \begin{aligned}
  j_a\simeq{}&-e\pnint f_{0n}\left(
     \frac{\partial\eps_n}{\partial p_a}
     +e\hbar\Omega^{n}_{ab}E_b
     -\hbar\Omega^{n}_{aj}\dot\lambda_j
     -2e\hbar^2\Gamma^{n}_{abj}E_b\dot\lambda_j\right)
   +e^2\hbar^2\pnint f'_{0n}\frac{\partial\eps_n}{\partial p_a}G^{n}_{bj}E_b\dot\lambda_j\\
   &-e\tau\pnint f'_{0n}\left[
     eE_b\frac{\partial\eps_n}{\partial p_b}
     \left(\frac{\partial\eps_n}{\partial p_a}-\hbar\Omega^{n}_{aj}\dot\lambda_j\right)
     -\left(\frac{\partial\eps_n}{\partial\lambda_j}\dot\lambda_j-\dot\mu\right)
     \left(\frac{\partial\eps_n}{\partial p_a}+e\hbar\Omega^{n}_{ab}E_b\right)\right].
  \end{aligned}
  \label{s:eq:current_expanded}
\end{equation}
The equilibrium group-velocity term vanishes after integration over the Brillouin zone.
Since a current can be pumped even at $\bm E=0$, we define the conductivity as the coefficient of the electric field, $j_a=j_a^{\mathrm{pump}}+\sigma_{ab}E_b+\mathcal O(E^2)$.
The field-independent part,
\begin{equation}
  j_a^{\mathrm{pump}}=e\hbar\pnint f_{0n}\Omega^{n}_{aj}\dot\lambda_j
   +e\tau\pnint f'_{0n}\frac{\partial\eps_n}{\partial p_a}
     \left(\frac{\partial\eps_n}{\partial\lambda_j}\dot\lambda_j-\dot\mu\right),
  \label{s:eq:pump}
\end{equation}
is the adiabatic (Thouless) pumping current~\cite{Thouless1983,Xiao2009} and its relaxation correction; the term proportional to $\dot\mu$ alone vanishes because $f'_{0n}\partial_{p_a}\eps_n=\partial_{p_a}f_{0n}$.
The conductivity is then
\begin{equation}
  \begin{aligned}
  \sigma_{ab}={}&-e^2\hbar\pnint f_{0n}\Omega^{n}_{ab}
   +e^2\hbar^2\pnint f_{0n}\left(2\Gamma^{n}_{abj}-\frac{\partial G^{n}_{bj}}{\partial p_a}\right)\dot\lambda_j
   -e^2\tau\pnint f'_{0n}\frac{\partial\eps_n}{\partial p_a}\frac{\partial\eps_n}{\partial p_b}\\
   &+e^2\tau\hbar\pnint f'_{0n}\left[
     \frac{\partial\eps_n}{\partial p_b}\Omega^{n}_{aj}\dot\lambda_j
     +\Omega^{n}_{ab}\left(\frac{\partial\eps_n}{\partial\lambda_j}\dot\lambda_j-\dot\mu\right)\right].
  \end{aligned}
  \label{s:eq:conductivity}
\end{equation}
The third term is the Drude conductivity.

\subsection{Hall conductivity}
\label{s:sec:hall_final}
The Hall conductivity $\sigma^{\mathrm H}_{ab}=(\sigma_{ab}-\sigma_{ba})/2$ is obtained by antisymmetrizing Eq.~\eqref{s:eq:conductivity} at a fixed instantaneous driving.
The symmetric Drude term drops out.
From the definition~\eqref{eq:def_Gamma}, the Christoffel symbols satisfy
\begin{equation}
  \Gamma^{n}_{abj}-\Gamma^{n}_{baj}
  =\frac{\partial G^{n}_{aj}}{\partial p_b}-\frac{\partial G^{n}_{bj}}{\partial p_a}.
  \label{s:eq:christoffel_difference}
\end{equation}
Using $\Omega^{n}_{ba}=-\Omega^{n}_{ab}$, we obtain
Eq.~\eqref{eq:general_Hall_conductivity} in the main text:
\begin{equation}
  \begin{aligned}
  \sigma^{\mathrm H}_{ab}={}&-e^2\hbar\pnint f_{0n}\Omega^{n}_{ab}
   +\frac{3e^2\hbar^2}{2}\pnint f_{0n}\left(\Gamma^{n}_{abj}-\Gamma^{n}_{baj}\right)\dot\lambda_j
   +\frac{e^2\tau\hbar}{2}\pnint f'_{0n}\left(
     \frac{\partial\eps_n}{\partial p_b}\Omega^{n}_{aj}
     -\frac{\partial\eps_n}{\partial p_a}\Omega^{n}_{bj}\right)\dot\lambda_j\\
   &+e^2\tau\hbar\pnint f'_{0n}\left(\frac{\partial\eps_n}{\partial\lambda_j}\dot\lambda_j-\dot\mu\right)\Omega^{n}_{ab}.
  \end{aligned}
  \label{s:eq:hall_final}
\end{equation}
We note that the Hall effect induced by the time modulation of the chemical potential could be investigated experimentally by applying a time-dependent gate voltage. If only $\mu$ is modulated periodically, the corresponding contribution is a total time derivative and does not contribute to the cycle average; it can thus be detected only as a time-dependent response. A detailed analysis is left for future work.

\subsection{Alternative form of the \texorpdfstring{$\tau$}{tau}-linear terms and the cycle average}
\label{s:sec:hall_average}
The Berry curvature $\Omega^{n}_{\mu\nu}$ is a closed two-form on the $(\bp,\blambda)$ space and satisfies the Bianchi identity
\begin{equation}
  \partial_j\Omega^{n}_{ab}+\partial_a\Omega^{n}_{bj}+\partial_b\Omega^{n}_{ja}=0,
  \label{s:eq:bianchi}
\end{equation}
where $\partial_a=\partial/\partial p_a$ and $\partial_j=\partial/\partial\lambda_j$.
The total time derivative of the anomalous Hall term is
\begin{equation}
  \frac{\dd\sigma^{\mathrm{AHE}}_{ab}}{\dd t}
  =-e^2\hbar\pnint\left(\partial_t f_{0n}\Omega^{n}_{ab}+f_{0n}\,\partial_j\Omega^{n}_{ab}\dot\lambda_j\right).
\end{equation}
Combining this with Eq.~\eqref{s:eq:bianchi}, we rewrite the last term of Eq.~\eqref{s:eq:hall_final} as
\begin{equation}
  \sigma^{\mathrm H,f}_{ab}
  =-\tau\frac{\dd\sigma^{\mathrm{AHE}}_{ab}}{\dd t}
   -e^2\tau\hbar\pnint f_{0n}\left(\partial_b\Omega^{n}_{aj}-\partial_a\Omega^{n}_{bj}\right)\dot\lambda_j .
\end{equation}
On the other hand, integrating $\sigma^{\mathrm H,\Omega}_{ab}$ by parts with $f'_{0n}\partial_a\eps_n=\partial_af_{0n}$ gives
\begin{equation}
  \sigma^{\mathrm H,\Omega}_{ab}
  =-\frac{e^2\tau\hbar}{2}\pnint f_{0n}\left(\partial_b\Omega^{n}_{aj}-\partial_a\Omega^{n}_{bj}\right)\dot\lambda_j .
\end{equation}
The sum of the two equations gives Eq.~\eqref{eq:tau_1_another_form} in the main text.

Let the parameters be periodic with period $2\pi/\omega$ and trace a closed path $\cC$ in parameter space.
Since $\sigma^{\mathrm{AHE}}_{ab}(t)$ is periodic, the first term of Eq.~\eqref{eq:tau_1_another_form} does not contribute to the cycle average.
The remaining terms are linear in $\dot\lambda_j$, and the time integral turns into a line integral along $\cC$, $\int_0^{2\pi/\omega}\dd t\,F_j(\blambda(t))\dot\lambda_j=\oint_{\cC}\dd\lambda_jF_j(\blambda)$.
Using Eq.~\eqref{s:eq:christoffel_difference}, we obtain
\begin{align}
  \langle\sigma^{\mathrm H,\Gamma}_{ab}\rangle
  &=\frac{\omega}{2\pi}\,\frac{3e^2\hbar^2}{2}\oint_{\cC}\dd\lambda_j\pnint f_{0n}
    \left(\partial_bG^{n}_{aj}-\partial_aG^{n}_{bj}\right),
  \label{s:eq:average_Gamma}\\
  \langle\sigma^{\mathrm H,\tau}_{ab}\rangle
  &=-\frac{\omega}{2\pi}\,\frac{3e^2\hbar\tau}{2}\oint_{\cC}\dd\lambda_j\pnint f_{0n}
    \left(\partial_b\Omega^{n}_{aj}-\partial_a\Omega^{n}_{bj}\right).
  \label{s:eq:average_tau}
\end{align}
Reversing the direction of $\cC$ reverses the sign of both averages. 
Using the Bianchi identity and Stokes' theorem, we obtain
\begin{align}
  \langle\sigma^{\mathrm H,\tau}_{ab}\rangle
  &=-\frac{\omega}{2\pi}\,\frac{3e^2\hbar\tau}{2}\oint_{\cC}\dd\lambda_j\pnint f_{0n}\partial_j\Omega^{n}_{ab}\nonumber\\
  &=-\frac{\omega}{2\pi}\,\frac{3e^2\hbar\tau}{2}\int_S \sum_{i<j}\pnint\left(\frac{\partial f_{0n}}{\partial\lambda_i}\frac{\partial \Omega^{n}_{ab}}{\partial \lambda_j}-\frac{\partial f_{0n}}{\partial\lambda_j}\frac{\partial \Omega^{n}_{ab}}{\partial \lambda_i}\right)\dd \lambda_i\wedge\dd\lambda_j,
  \label{s:eq:average_tau_stokes}
\end{align}
where $S$ is a surface in parameter space bounded by $\cC$.
Hence $\langle\sigma^{\mathrm H,\tau}_{ab}\rangle=0$ if the two-form in the integrand vanishes on $S$, which holds, for instance, if $\nabla_{\blambda}f_{0n}$ and $\nabla_{\blambda}\Omega^{n}_{ab}$ are parallel at each momentum.
Note that the same argument does not hold for $\langle\sigma^{\mathrm H,\Gamma}_{ab}\rangle$ since the Bianchi identity does not hold for $G^{n}_{ab}$.

A small-amplitude expansion of Eqs.~\eqref{s:eq:average_Gamma} and \eqref{s:eq:average_tau} is useful for understanding these Hall effects in the context of parametric driving.
For cyclic driving, the integrands evaluated at $\blambda_0$ do not contribute to the cycle average because $\oint_{\cC}\dd\lambda_j=0$.
Thus, to leading order in $\delta\blambda$,
\begin{align}
  \langle\sigma^{\mathrm H,\Gamma}_{ab}\rangle
  &\approx\frac{\omega}{2\pi}\,\frac{3e^2\hbar^2}{2}\int_0^{2\pi/\omega}\dd t\,
    \partial_{\lambda_i}\left[\pnint f_{0n}\left(\partial_bG^{n}_{aj}-\partial_aG^{n}_{bj}\right)\right]_{\blambda_0}\delta\lambda_i\dot{\lambda}_j,
  \label{s:eq:average_Gamma_extended}\\
  \langle\sigma^{\mathrm H,\tau}_{ab}\rangle
  &\approx-\frac{\omega}{2\pi}\,\frac{3e^2\hbar\tau}{2}\int_0^{2\pi/\omega}\dd t\,
    \partial_{\lambda_i}\left[\pnint f_{0n}\left(\partial_b\Omega^{n}_{aj}-\partial_a\Omega^{n}_{bj}\right)\right]_{\blambda_0}\delta\lambda_i\dot{\lambda}_j.
  \label{s:eq:average_tau_extended}
\end{align}
Since $\int_0^{2\pi/\omega}\dd t\,(\delta\lambda_i\dot\lambda_j+\delta\lambda_j\dot\lambda_i)=\oint_{\cC}\dd(\delta\lambda_i\delta\lambda_j)=0$ for any closed path, only the part antisymmetric in $i$ and $j$ survives, and these cycle-averaged conductivities are proportional to the directed area swept by the parameters ($\delta\blambda \times \dot{\delta\blambda}$).
For a circular trajectory of radius $u_0$ in a two-dimensional parameter space, this area is $\pm\pi u_0^2$, with the sign given by the handedness, and thus the cycle averages are proportional to $\omega u_0^2$.

\subsection{Time-reversal symmetry of the drive}
\label{s:sec:hall_trs}
Here we show that a periodic drive in which the parameters sweep a finite area
breaks time-reversal symmetry and thus allows the Hall response to emerge.
Suppose that each parameter has a definite parity $s_i=\pm1$ under time reversal,
$\Theta H(-\bp,\blambda)\Theta^{-1}=H(\bp,S\blambda)$ with $S=\mathrm{diag}(s_1,s_2,\dots)$.
Lattice displacements are even ($s_i=+1$), whereas spins are odd ($s_i=-1$).
The time-reversal condition for the driven Hamiltonian in the main text then reads
$H(\bp,\blambda(t_c+t))=H(\bp,S\blambda(t_c-t))$, which, for a generic dependence of $H$ on $\blambda$, requires
\begin{equation}
  \lambda_i(t_c+t)=s_i\lambda_i(t_c-t).
  \label{s:eq:trs_protocol}
\end{equation}
Consider the directed area spanned by two of the parameters, $A_{ij}=\frac{1}{2}\oint_{\cC}\left(\lambda_i\dd\lambda_j-\lambda_j\dd\lambda_i\right)$.
Under Eq.~\eqref{s:eq:trs_protocol}, the path is traversed in the opposite direction, $\lambda_i\to s_i\lambda_i$, and
$\dd\lambda_j\to-s_j\dd\lambda_j$.
Therefore, if time-reversal symmetry is preserved, $A_{ij}=-s_is_jA_{ij}$.
If $s_i=s_j$, as in both of our models, this gives $A_{ij}=0$, whereas no constraint arises if $s_i=-s_j$.
Conversely, if two parameters with the same time-reversal parity
sweep a finite area, the drive breaks time-reversal symmetry.

\section{Details of the axial-phonon model}
\label{s:sec:phonon}
In this section, we give the details of the honeycomb model with circular sublattice motion, Eq.~\eqref{eq:phonon-model} in the main text.
We explain why the displacement in the Bloch phase requires a covariant derivative in the displacement direction, and compare our evaluation with the one in which the Bloch phase refers to the equilibrium positions.
We set $\hbar=1$, so that $\bp=\bk$, and quote conductivities in units of $e^2/h$.

\subsection{Lattice, displacement, and hopping modulation}
\label{s:sec:phonon_model}
We consider a honeycomb lattice with primitive vectors $\bm a_1=a_0(\sqrt3/2,3/2)$ and $\bm a_2=a_0(-\sqrt3/2,3/2)$.
The nearest-neighbor vectors from sublattice $A$ to $B$ are
\begin{equation}
  \bd_1=a_0\left(\tfrac{\sqrt3}{2},\tfrac12\right),\qquad
  \bd_2=a_0\left(-\tfrac{\sqrt3}{2},\tfrac12\right),\qquad
  \bd_3=a_0(0,-1),
\end{equation}
where $a_0$ is the bond length.
Sublattice $A$ ($B$) has the on-site energy $+\Delta$ ($-\Delta$), which breaks inversion symmetry and opens a gap $2\Delta$ at the $K$ and $K'$ points.

The two sublattices rotate in the plane with a phase difference $\pi$, $\bu_A=\tfrac{u_0}{2}(\cos\omega t,\zeta\sin\omega t)$ and $\bu_B=-\bu_A$, where $\zeta=\pm1$ is the handedness of the motion.
Only the relative displacement,
\begin{equation}
  \bu(t)=\bu_B-\bu_A=-u_0(\cos\omega t,\zeta\sin\omega t),\qquad
  \dot\bu(t)=u_0\omega(\sin\omega t,-\zeta\cos\omega t),
  \label{s:eq:phonon_u}
\end{equation}
enters the electronic Hamiltonian.

To first order in $\bu$, the bond length changes as $|\bd_\ell+\bu|\simeq a_0+\bd_\ell\cdot\bu/a_0$.
Following Ref.~\cite{HamadaMurakami2020}, we assume a linear change of the hopping amplitudes,
\begin{equation}
  t_\ell(\bu)=t_0-\frac{\delta t_0}{a_0^2}\,\bu\cdot\bd_\ell,
  \label{s:eq:phonon_hopping}
\end{equation}
where $\delta t_0=-a_0\,\partial t_\ell/\partial|\bd_\ell|$ is the electron--lattice coupling constant, and $\delta t=\delta t_0u_0/a_0$ is the change of the hopping amplitude at $|\bu|=u_0$ for a bond parallel to $\bu$.
The real-space Hamiltonian is
\begin{equation}
  H=\sum_{\bm R}\sum_{\ell=1}^{3}t_\ell(\bu)\left(c^\dagger_{\bm R A}c_{\bm R+\bd_\ell,B}+\mathrm{h.c.}\right)
   +\Delta\sum_{\bm R}\left(n_{\bm R A}-n_{\bm R B}\right).
  \label{s:eq:phonon_realspace}
\end{equation}

\subsection{Bloch Hamiltonian with the instantaneous atomic positions}
\label{s:sec:phonon_bloch}
We define the Bloch basis with the instantaneous positions $\bm x_s=\bm R+\bm\rho_s+\bu_s$, where $\bm{R}$ is a lattice vector, $\bm{\rho}_s$ is the equilibrium position, and $\bu_s$ is the displacement from $\bm{\rho}_s$, as
\begin{equation}
  |\bk,s\rangle=\frac{1}{\sqrt N}\sum_{\bm R}e^{-\ii\bk\cdot(\bm R+\bm\rho_s+\bu_s)}|\bm R,s\rangle,\qquad s=A,B,
  \label{s:eq:phonon_basis}
\end{equation}
so that the bond from $A$ to $B$ carries the phase $e^{-\ii\bk\cdot(\bd_\ell+\bu)}$.
This choice corresponds to orbitals that are point-like and move rigidly with the atoms.
Expanding the phase to first order, $e^{-\ii\bk\cdot(\bd_\ell+\bu)}\simeq e^{-\ii\bk\cdot\bd_\ell}(1-\ii\bk\cdot\bu)$, and dropping terms of order $u_0^2$, we obtain
\begin{equation}
  H_{\mathrm{ph}}(\bk,\bu)=\bm h(\bk,\bu)\cdot\bm\sigma,\qquad
  \gamma(\bk,\bu)=\sum_{\ell=1}^{3}\left[t_0-\left(\frac{\delta t_0}{a_0^2}\bd_\ell+\ii t_0\bk\right)\cdot\bu\right]e^{-\ii\bk\cdot\bd_\ell},
  \label{s:eq:phonon_H}
\end{equation}
where $\bm h=(\RePart\gamma,-\ImPart\gamma,\Delta)$ and $\bm\sigma$ is the vector of Pauli matrices acting on the sublattice degree of freedom.

\subsection{Covariant derivative in the displacement direction}
\label{s:sec:phonon_covariant}
It is useful to compare Eq.~\eqref{s:eq:phonon_H} with the Hamiltonian in which the Fourier transform uses the equilibrium positions,
\begin{equation}
  \gamma_{\mathrm{per}}(\bk,\bu)=\sum_{\ell}t_\ell(\bu)e^{-\ii\bk\cdot\bd_\ell}.
  \label{s:eq:gamma_per}
\end{equation}
We call this the periodic gauge, because $H_{\mathrm{per}}(\bk+\bm b,\bu)=V_0^\dagger H_{\mathrm{per}}(\bk,\bu)V_0$ holds for a reciprocal lattice vector $\bm b$ with a constant unitary $V_0$. This choice of Bloch phase corresponds to the case where the electron hops between the equilibrium positions of the sites and they do not follow the lattice motion, in contrast to Eq.~\eqref{s:eq:phonon_basis}. 
In Ref.~\cite{HamadaMurakami2020}, the displacement enters only through the modulation of the hopping amplitudes, and the structure factors involve only the equilibrium bond vectors $\bd_\ell$; this corresponds to Eq.~\eqref{s:eq:gamma_per}.
Before the expansion in $\bu$, the Hamiltonian with the instantaneous positions is
\begin{equation}
  \gamma_{\mathrm{emb}}(\bk,\bu)=\sum_{\ell}t_\ell(\bu)e^{-\ii\bk\cdot(\bd_\ell+\bu)}
  =e^{-\ii\bk\cdot\bu}\gamma_{\mathrm{per}}(\bk,\bu),
\end{equation}
and Eq.~\eqref{s:eq:phonon_H} is its first-order expansion. 
The two Hamiltonians are related by a $\bk$- and $\bu$-dependent unitary transformation in the sublattice space,
\begin{equation}
  H_{\mathrm{emb}}=UH_{\mathrm{per}}U^\dagger,\qquad
  U=\mathrm{diag}\left(1,e^{\ii\theta}\right)=e^{\ii\theta P_B},\qquad
  \theta=\bk\cdot\bu,\qquad
  \bm h_{\mathrm{emb}}=R_z(\theta)\bm h_{\mathrm{per}},
  \label{s:eq:phonon_U}
\end{equation}
where $P_B=\mathrm{diag}(0,1)$ is the projector onto sublattice $B$ and $R_z(\theta)$ rotates the in-plane components of $\bm h$ by $\theta$.
The physical meaning of the covariant derivative is as follows.
In the basis~\eqref{s:eq:phonon_basis}, the basis vectors themselves depend on the displacement, $\partial_{u_j}|\bk,B\rangle=-\ii k_j|\bk,B\rangle$ relative to sublattice $A$.
For a state $|\psi\rangle=\sum_sc_s|\bk,s\rangle$, the derivative with respect to $u_j$ of the physical state is therefore $\partial_{u_j}|\psi\rangle=\sum_s[\partial_{u_j}c_s-\ii k_j(P_B)_{ss}c_s]|\bk,s\rangle$, i.e., the parameter derivative of the components should be supplemented by the connection $-\ii k_jP_B$ of the moving basis.
Correspondingly, the derivative of the Hamiltonian is replaced by the covariant derivative
\begin{equation}
  D_{u_j}H\equiv\partial_{u_j}H_{\mathrm{emb}}-\ii k_j\left[P_B,H_{\mathrm{emb}}\right]
  =U\left(\partial_{u_j}H_{\mathrm{per}}\right)U^\dagger,\qquad
  D_{u_j}\bm h=R_z(\theta)\,\partial_{u_j}\bm h_{\mathrm{per}},
  \label{s:eq:phonon_covariant}
\end{equation}
which we use in the interband matrix elements $A^{mn}_{u_j}$ entering $\Omega^{n}_{\mu\nu}$ and $G^{n}_{\mu\nu}$.
As a consequence, the quantum geometric quantities are periodic in reciprocal space.
On the other hand, the momentum derivatives are taken in the basis that follows the atoms, $\partial_{k_a}H_{\mathrm{emb}}=U(\partial_{k_a}H_{\mathrm{per}}+\ii u_a[P_B,H_{\mathrm{per}}])U^\dagger$, so that the velocity operator includes the displacement $u_a$ of the orbitals.

\subsection{Numerical evaluation and comparison of the conventions}
\label{s:sec:phonon_numerics}
In the main text, we use the embedded convention with the covariant derivative~\eqref{s:eq:phonon_covariant}, expanded to first order in $\bu$ (the first-order expansion of $U$, consistent with Eq.~\eqref{s:eq:phonon_H}).

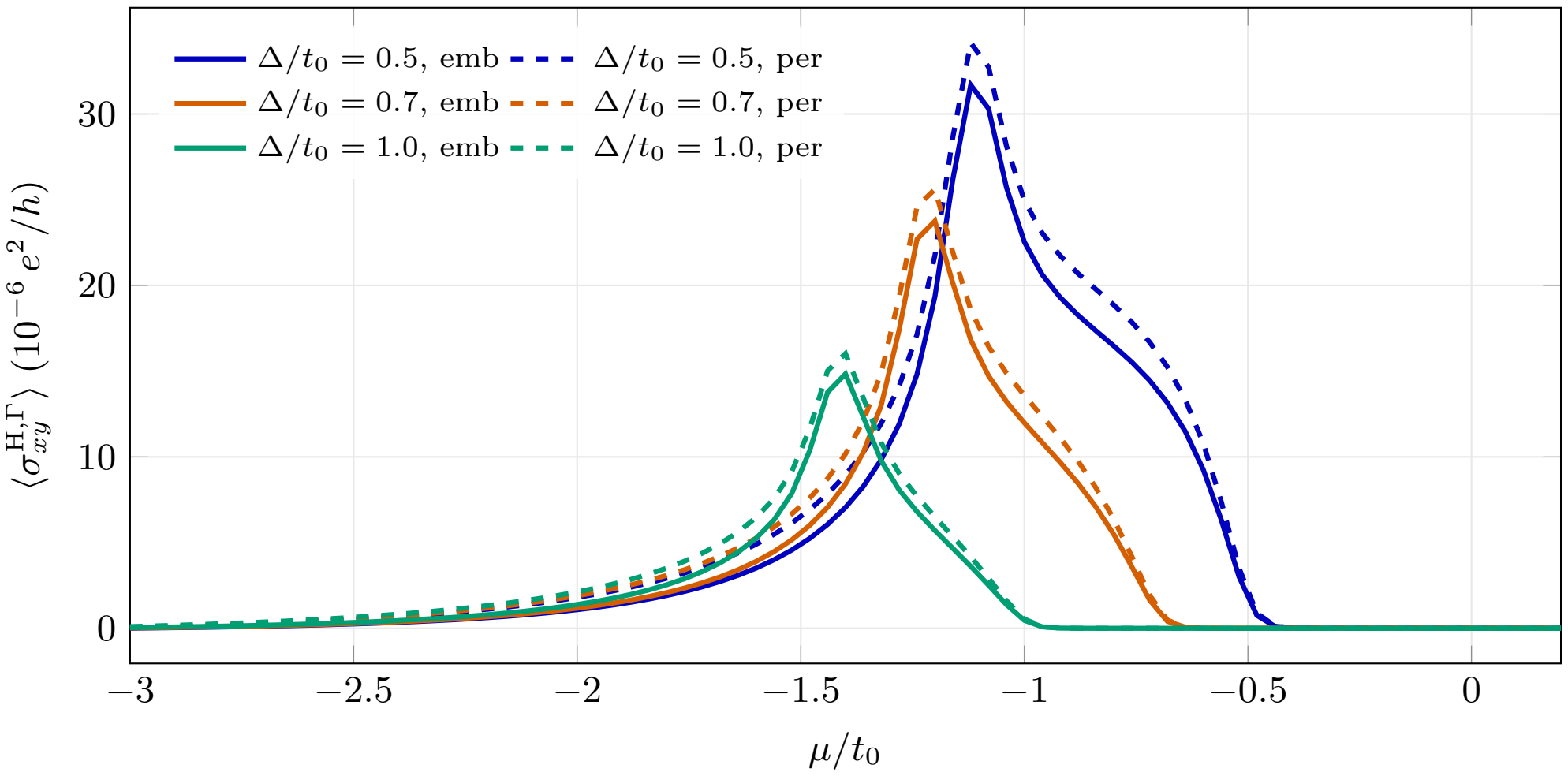
\begin{figure}[t]
  \centering
  \providecommand{\phononpaperdata}{../../data/phonon_paper}
\definecolor{vermillion}{RGB}{213,94,0}
\definecolor{bluishgreen}{RGB}{0,158,115}
\begin{tikzpicture}
\begin{axis}[width=12cm,height=5.5cm,scale only axis,grid=major,grid style={gray!18},xmin=-3,xmax=0.2,ymin=-2.0489045,ymax=36.197313,xlabel={$\mu/t_0$},ylabel={$\langle\sigma^{\mathrm{H},\Gamma}_{xy}\rangle\;(10^{-6}\,e^2/h)$},legend style={at={(0.02,0.97)},anchor=north west,font=\scriptsize,draw=none,fill=white,fill opacity=0.88,text opacity=1},legend columns=2,legend cell align=left]
\addplot[blue!75!black,solid,line width=1.2pt] table[col sep=comma,x=mu_over_t0,y=emb_B1,restrict expr to domain={\thisrow{delta}}{0.499:0.501}]{\phononpaperdata/phonon_gauge_comparison.csv};
\addlegendentry{$\Delta/t_0=0.5$, emb}
\addplot[blue!75!black,dashed,line width=1.2pt] table[col sep=comma,x=mu_over_t0,y=per_A,restrict expr to domain={\thisrow{delta}}{0.499:0.501}]{\phononpaperdata/phonon_gauge_comparison.csv};
\addlegendentry{$\Delta/t_0=0.5$, per}
\addplot[vermillion,solid,line width=1.2pt] table[col sep=comma,x=mu_over_t0,y=emb_B1,restrict expr to domain={\thisrow{delta}}{0.699:0.701}]{\phononpaperdata/phonon_gauge_comparison.csv};
\addlegendentry{$\Delta/t_0=0.7$, emb}
\addplot[vermillion,dashed,line width=1.2pt] table[col sep=comma,x=mu_over_t0,y=per_A,restrict expr to domain={\thisrow{delta}}{0.699:0.701}]{\phononpaperdata/phonon_gauge_comparison.csv};
\addlegendentry{$\Delta/t_0=0.7$, per}
\addplot[bluishgreen,solid,line width=1.2pt] table[col sep=comma,x=mu_over_t0,y=emb_B1,restrict expr to domain={\thisrow{delta}}{0.999:1.001}]{\phononpaperdata/phonon_gauge_comparison.csv};
\addlegendentry{$\Delta/t_0=1.0$, emb}
\addplot[bluishgreen,dashed,line width=1.2pt] table[col sep=comma,x=mu_over_t0,y=per_A,restrict expr to domain={\thisrow{delta}}{0.999:1.001}]{\phononpaperdata/phonon_gauge_comparison.csv};
\addlegendentry{$\Delta/t_0=1.0$, per}
\end{axis}
\end{tikzpicture}
  \caption{Cycle-averaged Hall conductivity $\langle\sigma^{\mathrm H,\Gamma}_{xy}\rangle$ of the axial-phonon model as a function of $\mu$ for the embedded convention with the covariant derivative (solid, used in the main text) and for the periodic convention (dashed). The parameters other than $\Delta$ and $\mu$ are the same as in Fig.~\ref{fig:Phonon_conductivity} in the main text.}
  \label{s:fig:gauge}
\end{figure}

Figure~\ref{s:fig:gauge} compares the cycle-averaged Hall conductivity in the embedded convention with that in the periodic convention, Eq.~\eqref{s:eq:gamma_per} with the plain derivatives.
Both conventions give a Fermi-surface response that vanishes in the gap and reverses its sign with $\zeta$, and the dependence on $\mu$ is similar.
The magnitude, however, differs: the periodic convention gives larger values by about $8\%$ at the peaks.
This comparison illustrates the sensitivity of the calculated magnitude to the assumed orbital motion. A quantitative treatment of a specific material could incorporate the response of Wannier functions to atomic displacements, for example using Wannier-function perturbation theory~\cite{LihmPark2021}.

\section{Details of the spin model}
\label{s:sec:spin}
In this section, we give the details of the model of Dirac electrons on a topological-insulator surface coupled to a precessing localized spin.

\subsection{Model and quantum geometry}
\label{s:sec:spin_model}
The Hamiltonian is given by
\begin{align}
  H(\bp,\bS)&=\eta p^2\sigma_0+\bm h\cdot\bm\sigma,\\
  \bm h&=v_F(\hat{\bm z}\times\bp)+J\bS\nonumber\\
  &=v_F\hat{\bm z}\times(\bp-\bp_0)+m\hat{\bm z},
  \label{s:eq:spin_H}
\end{align}
where
\begin{equation}
  \bp_0=\frac{J}{v_F}\hat{\bm z}\times\bS_\parallel,\qquad
  m=JS_z.
\end{equation}
Here, $\bS_\parallel=(S_x,S_y,0)$ is the in-plane component of the localized spin; $\bp_0$ is the position of the Dirac point shifted by $\bS_\parallel$, and $m$ is the Dirac mass.
The localized spin keeps its length $|\bS|=S_0$ and precesses on a tilted cone,
\begin{equation}
  \bS(t)=S_0R(\alpha)
  \begin{pmatrix}\sin\theta\cos\omega t\\ \zeta\sin\theta\sin\omega t\\ \cos\theta\end{pmatrix},
  \label{s:eq:spin_S}
\end{equation}
where $\alpha$ is the tilt of the precession axis from the $z$ axis, $\theta$ is the precession angle, and $\zeta=\pm1$ is the handedness.
Such a tilted precession is realized, e.g., in ferromagnetic resonance with the magnetization tilted by an in-plane magnetic field.

The energies of the upper ($n=+$) and lower ($n=-$) bands are $\eps_\pm=\eta p^2\pm E$ with $E=\sqrt{v_F^2p'^2+m^2}$ and $\bp'=\bp-\bp_0$.
For the massive Dirac model, $\Omega^{\pm}_{p_xp_y}=\mp v_F^2m/(2E^3)$.
Because $\bm h$ depends on the in-plane components $S_j$ ($j=x,y$) only through $\bp_0$, the mixed quantities satisfy
\begin{equation}
  \Omega^{n}_{aS_j}=-\frac{\partial p_{0c}}{\partial S_j}\Omega^{n}_{ac},\qquad
  G^{n}_{aS_j}=-\frac{\partial p_{0c}}{\partial S_j}G^{n}_{ac}\qquad(j=x,y).
  \label{s:eq:spin_mixed_identity}
\end{equation}
In particular, $\Omega^{n}_{p_xS_y}=\Omega^{n}_{p_yS_x}=0$.
The out-of-plane component gives $G^{n}_{aS_z}=n\,Jv_F^2m\,p'_a/(4E^5)$, which is a gradient field in $\bp'$ with zero rotation, $\partial_{p_y}G^{n}_{xS_z}-\partial_{p_x}G^{n}_{yS_z}=0$.
The group velocity is $\partial_{\bp}\eps_\pm=2\eta\bp\pm v_F^2\bp'/E$, and the parameter derivative at fixed $\bp$ is $\partial_{S_j}\eps_\pm=\pm Jh_j/E$.

\subsection{Cycle average of the \texorpdfstring{$\tau$}{tau}-linear term}
\label{s:sec:spin_tau}
Here, we show why $\langle\sigma^{\mathrm H,\tau}_{xy}\rangle$ vanishes in Fig.~\ref{fig:spin_conductivity}(b) in the main text, and that this cancellation relies on the constant length of $\bS$.
By Eq.~\eqref{s:eq:average_tau_stokes}, $\langle\sigma^{\mathrm H,\tau}_{xy}\rangle$ is given by the line integral along $\cC$ of the one-form
\begin{equation}
  F=\sum_n\int\frac{\dd^2p}{(2\pi\hbar)^2}f_{0n}\,\dd\Omega^{n}_{p_xp_y},
\end{equation}
where $\dd$ denotes the exterior derivative with respect to $\bS$ at fixed $\bp$.
Since $\Omega^{n}_{p_xp_y}=-nv_F^2m/(2E^3)$ depends on $\bS$ only through $S_z$ and $r\equiv|\bp-\bp_0|$, we have $\dd\Omega^{n}_{p_xp_y}=\partial_{S_z}\Omega^{n}_{p_xp_y}\,\dd S_z+\partial_r\Omega^{n}_{p_xp_y}\,\dd r$.
Writing $\bp_0=p_0(\cos\phi,\sin\phi)$, we obtain
\begin{equation}
  \dd r=-\frac{(\bp-\bp_0)\cdot\bp_0}{rp_0}\,\dd p_0
        -\frac{(\bp-\bp_0)\cdot(\hat{\bm z}\times\bp_0)}{r}\,\dd\phi .
\end{equation}
Note that $\dd r$ depends on $\bp$ and cannot be taken out of the momentum integral.
The factor $f_{0n}\,\partial_r\Omega^{n}_{p_xp_y}$ depends on $\bp$ only through $|\bp|$ and $|\bp-\bp_0|$, which are invariant under the reflection of $\bp$ across the line through the origin and $\bp_0$, as is the cutoff disk $|\bp-\bp_0|\le\Lambda$.
Since $(\bp-\bp_0)\cdot(\hat{\bm z}\times\bp_0)=\bp\cdot(\hat{\bm z}\times\bp_0)$ is odd under this reflection, the $\dd\phi$ term vanishes upon the momentum integration.
Furthermore, the integral is invariant under a simultaneous rotation of $\bp$ and $\bp_0$, so that the coefficients do not depend on $\phi$.
Hence
\begin{equation}
  F=h_1(S_z,p_0)\,\dd S_z+h_2(S_z,p_0)\,\dd p_0,\qquad
  \dd F=\left(\frac{\partial h_1}{\partial p_0}-\frac{\partial h_2}{\partial S_z}\right)\dd p_0\wedge\dd S_z ,
  \label{s:eq:spin_tau_oneform}
\end{equation}
with some functions $h_1$ and $h_2$.
This implies that $\langle\sigma^{\mathrm H,\tau}_{xy}\rangle$ is the flux of $\dd F$ through the area enclosed by the projection of $\cC$ onto the $(p_0,S_z)$ plane.
For $|\bS|=S_0$, the projected path lies on the arc $p_0^2+(JS_z/v_F)^2=(JS_0/v_F)^2$ and is traversed back and forth, enclosing no area; hence $\langle\sigma^{\mathrm H,\tau}_{xy}\rangle=0$ for any closed path with constant $|\bS|$, not only for the precession cone.
If $|\bS|$ varies along the path, the projected path generally encloses a finite area, and $\langle\sigma^{\mathrm H,\tau}_{xy}\rangle$ can be nonzero.
For $\eta=0$, however, $f_{0n}$ depends on $\bp$ only through $r$, and shifting the integration variable to $\bp-\bp_0$ shows that $h_1$ depends only on $S_z$ and that $h_2=0$; thus $\dd F=0$ for any path.

\fi

\end{document}